\documentclass[a4paper,11pt]{article}
\pdfoutput=1
\usepackage{jheppub}
\usepackage{booktabs}
\usepackage{mathrsfs}
\usepackage{tikz}
\usepackage{xcolor}
\usetikzlibrary{arrows.meta}

\title{Boundary terms, momenta, and the decoherence of the primordial curvature perturbation}

\author[a,b]{Yizhou Lu,}
\author[c]{Zhu Yi,}
\author[d,1]{Fengge Zhang\note{Corresponding author.}}
\affiliation[a]{Shanghai Institute for Mathematics and Interdisciplinary Sciences (SIMIS),\\Shanghai 200433, China}
\affiliation[b]{Research Institute of Intelligent Complex Systems, Fudan University,\\Shanghai 200433, China}
\affiliation[c]{Faculty of Arts and Sciences, Beijing Normal University,\\Zhuhai 519087, China}
\affiliation[d]{Institute for Gravitational Wave Astronomy, Henan Academy of Sciences,\\Zhengzhou, Henan 450046, China}
\emailAdd{luyz@simis.cn}
\emailAdd{yz@bnu.edu.cn}
\emailAdd{zhangfengge@hnas.ac.cn}

\abstract{
The equations of motion are insensitive to boundary terms in the action, yet such terms change the definition of the canonical momentum.
In single-field inflation, a cubic boundary term mixes other Fourier modes into the canonical momentum of a given mode.
Using this momentum to define the subsystem therefore changes which degrees of freedom are traced over, allowing boundary terms to dominate the loss of purity of a superhorizon curvature perturbation.
To avoid this ambiguity, we instead compute the Gaussian effective purity of the curvature perturbation and its time derivative.
By solving the gravitational constraints to second order, we show that the boundary contribution cancels for this pair of operators.
The remaining one-loop decoherence parameter grows as $\mathcal{P}_\zeta(aH/k)^3$ without slow-roll suppression.
For a momentum cutoff near the horizon, it reaches unity about five to six e-folds after horizon crossing.
We trace this unsuppressed growth to the nonlinear relation between the curvature perturbation and the inflaton fluctuation in spatially flat gauge.
Its coefficient depends on how the curvature perturbation is defined beyond linear order and is suppressed by $\epsilon^2$ for the inflaton fluctuation.
Finally, for any subsystem defined by the curvature perturbation and a conjugate momentum that commutes with the environment field operators, we derive a lower bound on the decoherence parameter from the equal-time squeezed bispectrum.
}


\begin{document}
\maketitle
\flushbottom

%=====================================================================
\section{Introduction}
\label{sec:intro}
%=====================================================================

In the standard picture of cosmology, a classical random field provides the initial conditions for the cosmic microwave background anisotropies and the large-scale structure.
The inflationary paradigm traces these initial conditions to quantum fluctuations in the early Universe~\cite{Mukhanov:1981xt,Hawking:1982cz,Starobinsky:1982ee,Guth:1982ec,Bardeen:1983qw}.
Understanding how a classical stochastic description emerges from this quantum state is a longstanding problem in cosmology~\cite{Brandenberger:1990bx,Calzetta:1995ys,Kiefer:1998qe}.

In the free theory of inflationary fluctuations, the state of the curvature perturbation $\zeta$ becomes highly squeezed outside the horizon, as the decaying mode becomes negligible.
A classical stochastic field then effectively describes the superhorizon evolution of $\zeta$~\cite{Grishchuk:1990bj,Albrecht:1992kf,Polarski:1995jg,Kiefer:2008ku}, while each pair of Fourier modes with opposite momenta remains in a pure state with large quantum discord between them~\cite{Martin:2015qta}.
Even beyond the Gaussian approximation, when the Wigner function can take negative values~\cite{Ireland:2026txt}, the probability distribution of $\zeta$ alone is sufficient to reproduce all equal-time correlators of $\zeta$.
These correlators probe only the diagonal of the density matrix in the field basis and leave the coherence between different field configurations undetermined.

Superhorizon modes later provide the classical initial conditions described above, yet in the free theory the modes $\pm\mathbf{k}$ remain jointly in a pure state.
Whether they lose their coherence is therefore a question about their interactions with other modes.
To study this for the Fourier mode $\zeta_{\mathbf{k}}$, which describes both modes $\pm\mathbf{k}$ since $\zeta_{-\mathbf{k}}=\zeta_{\mathbf{k}}^*$, we trace over its environment and examine the off-diagonal elements of the resulting reduced density matrix.
If the mode is entangled with its environment, then the state of the environment depends on the field configuration of the mode.
Each off-diagonal element is proportional to the overlap of the two corresponding environmental states.
As the magnitude of this overlap decreases, interference between the two configurations is suppressed, and the mode decoheres~\cite{Zurek:2003zz,Martineau:2006ki,Burgess:2006jn,Kiefer:2006je,Boyanovsky:2015tba,Hollowood:2017bil,Colas:2022hlq,Burgess:2024eng}.
In single-field inflation, cubic gravitational interactions couple the superhorizon mode to other modes, including short modes, which form its environment~\cite{Maldacena:2002vr}.
One can then ask whether these interactions decohere the mode before inflation ends and, if so, how soon after horizon crossing~\cite{Burgess:2014eoa,Nelson:2016kjm,Shandera:2017qkg,Martin:2018zbe,Brahma:2020zpk,Burgess:2022nwu,Lopez:2025arw}.

The estimates of the decoherence time for a superhorizon mode differ by many e-folds in the literature.
With the canonical momentum of the action in Eq.~\eqref{eq:action}, a cubic boundary term drives a rapid loss of purity: the one-loop decoherence parameter grows as $(\mathcal{P}_\zeta/\epsilon^2)(aH/k)^6$~\cite{Sou:2022nsd,Sano:2025ird}.
On the other hand, Ref.~\cite{Burgess:2025dwm} removes these boundary terms by a canonical transformation and uses the bulk interactions and the canonical momentum of the action obtained after the field redefinition in Ref.~\cite{Maldacena:2002vr}.
For a scalar environment, these interactions give a much smaller contribution of order $\epsilon^2\mathcal{P}_\zeta(aH/k)^3$.
With the same canonical momentum, the cubic interaction that couples the system mode simultaneously to a short scalar mode and a short tensor mode gives a contribution with one fewer power of $\epsilon$ that grows only as $a^2$~\cite{Burgess:2026jyc}.
An analogous boundary term, corresponding to the local phase of the Wheeler-DeWitt wavefunction, also contributes to the decoherence of primordial gravitons~\cite{Ning:2023ybc}.

The role of the cubic boundary term is most easily seen in the wavefunction of $\zeta$.
A boundary term $B[\zeta]$ multiplies the wavefunction by a phase that cancels in every equal-time field correlator~\cite{Braglia:2024zsl,Ema:2026gat,Kawaguchi:2024lsw}.
In an off-diagonal element of the reduced density matrix, the system mode takes different values in the bra and the ket.
A cubic term coupling the system mode to two environment modes thus leaves a relative phase that varies with the environment modes.
Integrating over the environment modes can strongly suppress the off-diagonal element~\cite{Sou:2022nsd,Sano:2025ird}.

Equivalently, we can keep the physical state fixed and account for the boundary term through the transformation of the canonical momentum.
This description shows why specifying the field operator and the range of wavelengths to trace over is not sufficient to define the subsystem~\cite{Zanardi:2004zz,Burgess:2024heo}.
Consider two Lagrangians that differ by $\mathrm{d}B/\mathrm{d}t$.
They give the same equations of motion, but their canonical momenta differ by the functional derivative of $B$.
For a translation-invariant quadratic $B$, this shift acts entirely within the modes $\pm\mathbf{k}$ and their joint purity remains invariant.
For a cubic boundary term $B$, the shift contains products of two environment modes.
The same environment modes that enter the relative phase in the reduced density matrix now enter the canonical momentum of the system mode.
Using the canonical momentum of each Lagrangian therefore amounts to computing the purities of two different subsystems~\cite{Burgess:2025dwm,Gundhi:2024vjq,Mas:2026hzq}.
This differs from the dependence of the vacuum on the canonical variables when the vacuum is defined to minimize the Hamiltonian~\cite{Fulling:1979ac,Grain:2019vnq,Agocs:2020yjm,Sou:2024tjv}, which changes the state rather than the subsystem.

Environment degrees of freedom can enter the canonical momentum even without nonlinear boundary terms: in two-field inflation, the canonical momentum of the curvature perturbation already contains the entropic perturbation at linear order when the background trajectory turns~\cite{Cielo:2026njg,Banerjee:2026wne}.
A prescription that removes environment operators from the system momentum~\cite{Sano:2025ird} therefore requires an independent specification of those operators.

In this paper, we specify the subsystem by the curvature perturbation $\hat\zeta_{\mathbf{k}}$ and its time derivative $\dot{\hat\zeta}_{\mathbf{k}}$.
Both operators are insensitive to boundary terms in the action.
Specifying a system by its position and velocity has been proposed on operational grounds for open quantum systems~\cite{Gundhi:2024vjq}, and Ref.~\cite{Mas:2026hzq}, which appeared after the first version of this paper, formulates the same choice in terms of the algebra that these operators generate.
Following Ref.~\cite{Sano:2025ird}, we compute the Gaussian effective purity $\mathscr{P}_{\rm eff}$ directly from their two-point correlators.
The wavefunction, however, gives correlators of $\zeta$ and its canonical momentum rather than of $\dot\zeta$, so we express $\dot\zeta$ in terms of the canonical momentum by solving the gravitational constraints to second order in perturbations.
For scalar perturbations, the solution shows that all quadratic terms of order $\epsilon^0$ belong to the boundary contribution, so subtracting it leaves $2a^3\epsilon\dot\zeta$ together with a quadratic term $\epsilon Q$ carrying the same factor of $\epsilon$.
This term therefore enters $\dot\zeta$ without slow-roll suppression compared with the linear term and cannot be neglected alongside the bulk interactions.
Moreover, the boundary contribution depends only on the field and $\epsilon Q$ involves only environment modes, so both commute with the system field and $2a^3\epsilon\dot{\hat\zeta}_{-\mathbf{k}}$ is canonically conjugate to $\hat\zeta_{\mathbf{k}}$ to second order in perturbations.
We quantify the loss of purity by the decoherence parameter $\Delta_k$, which enters at one loop through $\mathscr{P}_{\rm eff}\simeq 1/(1+\Delta_k)$.
The decoherence time is then defined as the first time at which $\Delta_k=1$.

The resulting decoherence parameter carries no slow-roll suppression.
To see why, we repeat the calculation in spatially flat gauge.
In this gauge, the rescaled inflaton fluctuation $\zeta_n$ satisfies $\zeta=\zeta_n+f$ to second order in perturbations.
This field redefinition brings the cubic interactions in the action to $\mathcal{O}(\epsilon^2)$ up to boundary terms~\cite{Maldacena:2002vr,Nelson:2016kjm}.
Even in the limit where $\zeta_n$ becomes free, the quadratic term $f$ makes a superhorizon mode of $\zeta$ depend on products of two environment modes.
This nonlinear relation accounts for the full unsuppressed decoherence, while the canonical variables of $\zeta_n$ decohere with an extra factor of $\epsilon^2$.
This explains the smaller rate in Ref.~\cite{Burgess:2025dwm}.
Independence from boundary terms does not by itself single out $\zeta$, since $\zeta_n$ and its time derivative are equally independent of them.
We keep $\zeta$ because it is the standard late-time observable.

The dependence of the purity on the choice of subsystem raises the question of how strongly field correlators constrain the purity.
In Lindblad models, changing the coupling to an external environment can alter the power spectrum and trispectrum~\cite{Martin:2018zbe,Martin:2018lin}.
Here we vary the system momentum with the same dynamics and state, leaving every equal-time field correlator unchanged.
The squeezed bispectrum nevertheless constrains the loss of purity by fixing the real part of the cubic wavefunction coefficient~\cite{DuasoPueyo:2024usw}.
Any conjugate momentum that commutes with the environment field operators differs from the canonical momentum only by a functional of $\zeta$, which acts as a field-dependent phase and changes only the imaginary part of this coefficient.
Since $\Delta_k$ at one loop is an integral of the absolute square of the effective cubic wavefunction coefficient with a positive weight, the real part alone gives a lower bound common to all such momenta.

\paragraph{Summary of results.}
\begin{itemize}
\item Through second order in scalar perturbations, the functional derivative of the local Hamilton-Jacobi functional accounts for all quadratic terms of order $\epsilon^0$ in the canonical momentum, as shown in Eq.~\eqref{eq:identity}.
For the curvature perturbation and its time derivative, the entire contribution growing as $a^6$ cancels.
The quadratic term $\epsilon Q$ contributes at the same order as the bulk interactions.
\item At one loop and to leading order in slow roll, the dominant contribution to $\Delta_k$ is a short-distance contact term proportional to $\mathcal{P}_\zeta(aH/k)^3$.
For scalar environment modes in the band $k<q<aH$, the coefficient at leading order in $k/q$ is $7/6$ if we subtract only the boundary contribution from the canonical momentum and $11122/525$ if we use $\dot{\hat\zeta}_{\mathbf{k}}$, as shown in Table~\ref{tab:choices}.
For the latter choice, with $\mathcal{P}_\zeta=2.1\times10^{-9}$, $\Delta_k$ reaches unity about five to six e-folds after horizon crossing.
The smooth time windows studied in Sec.~\ref{sec:result} give similar times at the estimated minima of the window-averaged decoherence parameter.
\item The quadratic field redefinition in Eq.~\eqref{eq:f} accounts for the full unsuppressed contribution in Eq.~\eqref{eq:Delta-result}.
For the inflaton fluctuation in spatially flat gauge, the coefficient of $(aH/k)^3$ is suppressed by a factor of order $\epsilon^2$.
\item The equal-time squeezed bispectrum gives the lower bound in Eq.~\eqref{eq:IR-bound} on $\Delta_k$ for any conjugate momentum that commutes with the environment field operators.
This argument does not extend to $\dot{\hat\zeta}_{\mathbf{k}}$, which contains environment momenta.
\end{itemize}

Beyond the slow-roll short-distance calculation, we examine two further regimes.
Modes longer than the system mode act as a random spatial dilatation and, for an observer in a patch of inverse size $k_L$, give a subleading logarithmic contribution $4\mathcal{P}_\zeta(aH/k)^2\ln(k/k_L)$ whose coefficient is independent of the short-distance prescription.
In addition, a transient phase of ultra-slow roll shortens the decoherence time for modes that cross the horizon shortly before its onset.

\paragraph{Outline of the paper.}
Section~\ref{sec:purity} expresses the Gaussian effective purity at one loop in terms of an effective cubic wavefunction coefficient.
In Sec.~\ref{sec:momentum} we derive the relation between the canonical momentum and $\dot\zeta$ from the gravitational constraints.
Section~\ref{sec:result} gives both calculations of the purity in slow roll and examines its dependence on the momentum cutoff and the time window.
In Sec.~\ref{sec:layers} we compare the choices of momentum, field variable, and observer frame, derive the bispectrum bound, and give a phase-space interpretation of the results.
Section~\ref{sec:usr} treats ultra-slow roll, and Sec.~\ref{sec:discussion} discusses the physical implications.
Appendices~\ref{app:gaussian-split}-\ref{app:observer} collect the technical derivations.

%=====================================================================
\section{Purity relative to a pair of operators}
\label{sec:purity}
%=====================================================================

We consider canonical single-field inflation
\begin{equation}
S = \frac{1}{2}\int\mathrm{d}^4x\sqrt{-g}\left[R^{(4)} - g^{\mu\nu}\partial_\mu\phi\partial_\nu\phi - 2V(\phi)\right] - \int_{\partial\mathcal{M}}\mathrm{d}^3x\sqrt{h}\,K,
\label{eq:action}
\end{equation}
where the Gibbons-Hawking-York boundary term on initial and final time slices $\partial\mathcal{M}$ ensures a well-posed Dirichlet variational principle for the induced spatial metric $h_{ij}$, with $K$ the trace of its extrinsic curvature.
We take $M_{\rm Pl} \equiv (8\pi G)^{-1/2} = 1$, and work in comoving gauge of perturbation theory, where the inflaton fluctuation vanishes, $\delta\phi = 0$.
The ADM decomposition of the metric is given by
\begin{equation}
\mathrm{d}s^2 = -N^2\,\mathrm{d}t^2 + h_{ij}\left(\mathrm{d}x^i + N^i\mathrm{d}t\right)\left(\mathrm{d}x^j + N^j\mathrm{d}t\right),
\qquad
h_{ij} = a^2\mathrm{e}^{2\zeta}\delta_{ij},
\label{eq:metric}
\end{equation}
where $a(t)$, $\zeta$, $N$, and $N^i$ are the scale factor, the primordial curvature perturbation, the lapse function, and the shift function, respectively.
Before quantization, we solve the Hamiltonian and momentum constraints for the lapse and the shift in terms of $\zeta$ and its conjugate momentum.
We then quantize these canonical variables, so the constraint relations hold as operator identities rather than as conditions on the state.
Operators carry a hat, while the corresponding symbols without hats denote field configurations or classical phase-space functions.
The state is described by its wavefunctional in the field basis~\cite{Maldacena:2002vr,Pimentel:2013gza},
\begin{equation}
\begin{aligned}
\Psi[\zeta] = \mathcal{N}\exp\Big[&-\frac12\int_{\mathbf{k}_1,\mathbf{k}_2}\psi_2\,\zeta_{\mathbf{k}_1}\zeta_{\mathbf{k}_2}\,(2\pi)^3\delta^3(\mathbf{k}_1+\mathbf{k}_2)\\
&-\frac16\int_{\mathbf{k}_1,\mathbf{k}_2,\mathbf{k}_3}\psi_3\,\zeta_{\mathbf{k}_1}\zeta_{\mathbf{k}_2}\zeta_{\mathbf{k}_3}\,(2\pi)^3\delta^3(\mathbf{k}_1+\mathbf{k}_2+\mathbf{k}_3) + \dots\Big],
\end{aligned}
\label{eq:wavefunction}
\end{equation}
where $\mathcal{N}$ is a normalization constant and $\int_{\mathbf{k}} \equiv (2\pi)^{-3}\int\mathrm{d}^3k$.
Normalizability requires $\mathrm{Re}\,\psi_2(k) > 0$, and we take $\psi_3(\mathbf{k}_1,\mathbf{k}_2,\mathbf{k}_3)$ symmetric in its three momentum arguments, so the tree-level power spectrum and bispectrum take the form
\begin{equation}
\langle\hat\zeta_{\mathbf{k}}\hat\zeta_{-\mathbf{k}}\rangle' = P_k = \frac{1}{2\,\mathrm{Re}\,\psi_2(k)},
\qquad
\langle\hat\zeta_{\mathbf{k}_1}\hat\zeta_{\mathbf{k}_2}\hat\zeta_{\mathbf{k}_3}\rangle' = -2\,\mathrm{Re}\,\psi_3(\mathbf{k}_1,\mathbf{k}_2,\mathbf{k}_3)\,P_{k_1}P_{k_2}P_{k_3},
\label{eq:correlators-psi}
\end{equation}
where a prime on a correlator denotes the removal of the momentum-conserving factor $(2\pi)^3\delta^3(\sum_i \mathbf{k}_i)$.
The quadratic wavefunction coefficient splits into a bulk and a boundary contribution,
\begin{equation}
\psi_2(k) = A_k + \psi_2^{\rm bdy}(k),
\qquad
A_k = -\mathrm{i}z^2\frac{g_k'}{g_k},
\qquad
(z^2g_k')' + z^2k^2g_k = 0,
\label{eq:psi2-split}
\end{equation}
where $z^2 \equiv 2a^2\epsilon$ with the slow-roll parameter $\epsilon \equiv -\dot H/H^2$.
The bulk kernel $A_k$ comes from the bulk quadratic action without boundary terms, and the mode function $g_k$ satisfies Bunch-Davies initial conditions.
The boundary part is the purely imaginary contribution from quadratic boundary terms on the equal-time slice, which multiply the wavefunctional by a pure phase, as shown in Appendix~\ref{app:gaussian-split}.
At leading order in slow roll, $g_k = (1-\mathrm{i}k\tau)\mathrm{e}^{\mathrm{i}k\tau}$ up to a constant factor.
Here a dot denotes a derivative with respect to the cosmic time $t$, a prime on a time-dependent function denotes a derivative with respect to the conformal time $\tau$ ($\mathrm{d}\tau \equiv \mathrm{d}t/a$), and $H \equiv \dot a/a$ is the Hubble parameter.
Since the boundary part is purely imaginary, the power spectrum depends only on the bulk kernel, $P_k = 1/(2\,\mathrm{Re}\,A_k)$.
The dimensionless power spectrum $\mathcal{P}_\zeta \equiv k^3P_k/(2\pi^2)$ approaches $H^2/(8\pi^2\epsilon)$ after horizon crossing in slow roll.

The system of interest is a pair of modes $\pm\mathbf{k}$ outside the horizon.
For any pair of system operators $(\hat X,\hat Y)$, we define the Gaussian effective purity as
\begin{equation}
\mathscr{P}_{\rm eff}[\hat X,\hat Y] \equiv \frac{|\langle[\hat X_{\mathbf{k}},\hat Y_{-\mathbf{k}}]\rangle'|^2}{4\det M},
\qquad
M \equiv \begin{pmatrix}
\langle\hat X_{\mathbf{k}}\hat X_{-\mathbf{k}}\rangle' & \frac{1}{2}\langle\{\hat X_{\mathbf{k}},\hat Y_{-\mathbf{k}}\}\rangle' \\
\frac{1}{2}\langle\{\hat Y_{\mathbf{k}},\hat X_{-\mathbf{k}}\}\rangle' & \langle\hat Y_{\mathbf{k}}\hat Y_{-\mathbf{k}}\rangle'
\end{pmatrix},
\label{eq:Peff}
\end{equation}
where $M$ is the symmetrized covariance matrix and braces denote the anticommutator.
For the canonical variables $(\hat\zeta_{\mathbf{k}},\hat\pi_{\mathbf{k}})$, where $\hat\pi$ is the momentum conjugate to the field in the bulk quadratic action, it gives the purity of the Gaussian part of the reduced density matrix, which agrees with the full one-loop purity~\cite{Sano:2025ird}.
For any other choice of system operators, it measures the purity of the effective Gaussian state reconstructed from their two-point correlators, without requiring an explicit partial trace over the environment.

Suppose that the system operators differ from the canonical variables by quadratic terms in environment modes,
\begin{equation}
\begin{aligned}
\hat X_{\mathbf{k}} &= \hat\zeta_{\mathbf{k}} + \hat F_{\mathbf{k}},
&\qquad
\hat Y_{\mathbf{k}} &= \hat\pi_{\mathbf{k}} + \hat G_{\mathbf{k}},
\\
\hat F_{\mathbf{k}}\Psi_0 &= \int_{\mathbf{q}}\mathscr{F}(\mathbf{q},\mathbf{p})\,\hat\zeta_{\mathbf{q}}\hat\zeta_{\mathbf{p}}\Psi_0,
&\qquad
\hat G_{\mathbf{k}}\Psi_0 &= \int_{\mathbf{q}}\mathscr{G}(\mathbf{q},\mathbf{p})\,\hat\zeta_{\mathbf{q}}\hat\zeta_{\mathbf{p}}\Psi_0,
\end{aligned}
\label{eq:XY-FG}
\end{equation}
where $\Psi_0$ is the Gaussian state, $\mathbf{p} \equiv \mathbf{k} - \mathbf{q}$, and the kernels $\mathscr{F}$ and $\mathscr{G}$ are symmetric in their two arguments.
The bulk momentum acts on the Gaussian state as $\hat\pi_{\mathbf{q}}\Psi_0 = \mathrm{i}A_q\hat\zeta_{\mathbf{q}}\Psi_0$, so environment momenta in $\hat F$ and $\hat G$ reduce to multiples of the environment fields.
At one-loop order (second order in the cubic couplings), $\mathscr{P}_{\rm eff} \simeq 1/(1+\Delta_k)$, up to two-loop corrections of fourth order in the cubic couplings, with the decoherence parameter
\begin{equation}
\begin{aligned}
\Delta_k &= 2P_k\int_{\mathbf{q}}P_qP_{|\mathbf{k}-\mathbf{q}|}\,\big|\psi_3^{\rm eff}(-\mathbf{k},\mathbf{q},\mathbf{p})\big|^2,
\\
\psi_3^{\rm eff}(-\mathbf{k},\mathbf{q},\mathbf{p}) &\equiv \psi_3(-\mathbf{k},\mathbf{q},\mathbf{p}) - 2A_k\mathscr{F}(\mathbf{q},\mathbf{p}) - 2\mathrm{i}\mathscr{G}(\mathbf{q},\mathbf{p}).
\end{aligned}
\label{eq:lemma}
\end{equation}
Diagrammatically, $\Delta_k$ is a one-loop integral joining two effective cubic vertices by two environment propagators.
For $\hat F = \hat G = 0$, this expression reduces to the canonical one-loop decoherence parameter used in Ref.~\cite{Sano:2025ird}.
Equation~\eqref{eq:lemma} follows from a unitary operator that entangles the system and environment and maps the canonical variables onto the system operators at one loop, up to a common factor that cancels in the effective purity.
The effective purity therefore equals the canonical purity of the rotated state, as derived in Appendix~\ref{app:lemma}.

Equation~\eqref{eq:lemma} has a direct physical interpretation, which Sec.~\ref{sec:picture} uses.
For a Gaussian state with $\hat F = 0$, where $\hat G_{\mathbf{k}}$ is a noise term exclusively from environment modes, Wick's theorem gives
\begin{equation}
\langle \hat G_{\mathbf{k}}\hat G_{-\mathbf{k}}\rangle' = 2\int_{\mathbf{q}} P_q P_{|\mathbf{k}-\mathbf{q}|}\,|\mathscr{G}(\mathbf{q},\mathbf{p})|^2,
\end{equation}
so that Eq.~\eqref{eq:lemma} reduces to
\begin{equation}
\Delta_k = 4P_k\,\langle \hat G_{\mathbf{k}}\hat G_{-\mathbf{k}}\rangle' = \frac{\langle \hat G_{\mathbf{k}}\hat G_{-\mathbf{k}}\rangle'}{1/(4P_k)}.
\label{eq:Delta-noise}
\end{equation}
The decoherence parameter is thus the noise variance divided by the variance $1/(4P_k)$ of the momentum at fixed field value.

\subsection{Subsystems defined by observables}
\label{sec:observables}

The purity of a subsystem is a property of the quantum state together with the algebra of observables that defines it~\cite{Zanardi:2004zz}.
Consider a total time derivative added to the Lagrangian, $L \to \tilde L = L + \mathrm{d}\ell[\zeta,t]/\mathrm{d}t$.
This modification leaves the Euler-Lagrange equations unchanged and shifts the symplectic potential as $\Theta \to \Theta + \delta\ell$~\cite{Iyer:1994ys,Harlow:2019yfa}.
Since $\delta^2\ell = 0$, the symplectic form $\Omega = \delta\Theta$ and the resulting observable algebra are preserved.
Under the Legendre transform, however, the canonical momentum and the Hamiltonian shift to
\begin{equation}
\tilde\pi = \pi + \frac{\delta\ell}{\delta\zeta},
\qquad
\tilde H(\zeta,\tilde\pi,t) = H\!\left(\zeta,\tilde\pi - \frac{\delta\ell}{\delta\zeta},t\right) - \partial_t\ell[\zeta,t].
\label{eq:total-deriv-H}
\end{equation}
At the same time, the total time derivative adds the boundary term $\ell[\zeta,t]$ to the action on the equal-time slice, multiplying the field-basis wavefunctional by a local phase,
\begin{equation}
\tilde\Psi[\zeta,t] = \mathrm{e}^{\mathrm{i}\ell[\zeta,t]}\,\Psi[\zeta,t].
\label{eq:total-deriv-shift}
\end{equation}
In the Schr\"odinger equation, the $-\partial_t\ell$ term in $\tilde H$ cancels the explicit time derivative of this phase, so the Heisenberg-picture evolution of the field and its time derivative is unaffected.
For the same early-time vacuum state, the two descriptions are therefore related by the time-dependent unitary $\mathrm{e}^{\mathrm{i}\ell[\hat\zeta,t]}$: every correlator of observables built from the field and its time derivative is invariant, and a total time derivative cannot affect the purity of any subsystem specified by fixed phase-space functions.

What changes under $L \to \tilde L$ is the phase-space function assigned to the canonical momentum in Eq.~\eqref{eq:total-deriv-H}.
When $\ell$ couples one system mode to two environment modes, the shift mixes environment modes into the canonical momentum of the system mode.
The canonical variables $(\hat\zeta_{\mathbf{k}},\hat\pi_{\mathbf{k}})$ and $(\hat\zeta_{\mathbf{k}},\hat{\tilde\pi}_{\mathbf{k}})$ then generate different subalgebras and define different subsystems of the same physical state.
This change of subsystem is the origin of the boundary-term contribution to decoherence found in Refs.~\cite{Sou:2022nsd,Ning:2023ybc,Sano:2025ird}.

To define a subsystem independent of $\ell$, we choose the variables $(\hat\zeta_{\mathbf{k}},\dot{\hat\zeta}_{\mathbf{k}})$.
Evaluating the field operator on neighboring slices determines both directly.
Any background reparameterization of the same slicing, such as conformal time or the number of e-folds, merely rescales the time derivative by a classical function of time, which leaves the generated subalgebra unchanged and cancels identically in Eq.~\eqref{eq:Peff}.
Once the field variable and the frame of the short modes are chosen, as discussed in Sec.~\ref{sec:choice-field}, the subsystem is fixed by the hypersurfaces on which $\zeta$ is measured, and it depends neither on the choice of boundary terms in the action nor on the background time coordinate used to label those slices.

%=====================================================================
\section{The momentum of the curvature perturbation}
\label{sec:momentum}
%=====================================================================

The momentum conjugate to $\zeta$ is $\pi_o = -2\sqrt{h}\,K$, where $\sqrt{h} = a^3\mathrm{e}^{3\zeta}$ is the spatial volume element and $K$ is the trace of the extrinsic curvature of the equal-time slices.
It depends on $\zeta$ and $\dot\zeta$ through the lapse and shift, which at first order read~\cite{Maldacena:2002vr}
\begin{equation}
N = 1 + \frac{\dot\zeta}{H},
\qquad
N_i = \partial_i\left(-\frac{\zeta}{H} + \chi\right),
\qquad
\partial^2\chi = a^2\epsilon\dot\zeta.
\label{eq:N-Ni-first}
\end{equation}
Solving the constraints to second order in perturbations in Appendix~\ref{app:constraints}, we express this momentum in terms of $\zeta$ and $\dot\zeta$ and obtain
\begin{equation}
\boxed{\;\pi_o = \frac{\delta B}{\delta\zeta} + 2a^3\epsilon\,\dot\zeta + \epsilon\,Q + \mathcal{O}(\epsilon^2)\;}
\label{eq:identity}
\end{equation}
where $Q$ is quadratic in the perturbations and given in Eq.~\eqref{eq:Q-realspace}, and
\begin{equation}
B = \int\mathrm{d}^3x\left[-2a^3H\mathrm{e}^{3\zeta} + \frac{a}{H}\mathrm{e}^{\zeta}(\partial\zeta)^2 - \frac{(\partial\zeta)^2\partial^2\zeta}{4aH^3}\right].
\label{eq:B}
\end{equation}
Since the constraints are solved before quantization, as discussed in Sec.~\ref{sec:purity}, and Eq.~\eqref{eq:identity} follows from the constraints at a given time alone, it lifts directly to an operator relation.
It holds in any state, for any triangle of momenta, and for any time dependence of the modes and of the background, including ultra-slow roll, provided that $\epsilon$ is small.
When Eq.~\eqref{eq:identity} is promoted to an operator identity, the only potential ambiguity is the operator ordering inside $Q$, which shifts the momentum only by a c-number at zero wavenumber and therefore does not affect the modes considered here.

The cubic part of $B$ is precisely the set of $\mathcal{O}(\epsilon^0)$ cubic boundary terms of the action~\cite{Arroja:2011yj,Burrage:2011hd,Ning:2023ybc}.
Its $\zeta^3$ term is the source of the fast decoherence in Refs.~\cite{Sou:2022nsd,Sano:2025ird}.
Since $B$ enters the Lagrangian as a total time derivative, it shifts the canonical momentum by its functional derivative and multiplies the wavefunction by a phase, regardless of the state, as shown in Sec.~\ref{sec:observables}.

The functional $B$ is the local Hamilton-Jacobi functional of inflation~\cite{Salopek:1990jq,Parry:1993mw},
\begin{equation}
B = \int\mathrm{d}^3x\sqrt{h}\left[-2H + \frac{R}{2H} + \frac{1}{2H^3}\left(R_{ij}R^{ij} - \frac38R^2\right)\right],
\label{eq:HJ}
\end{equation}
evaluated on the metric in Eq.~\eqref{eq:metric} to cubic order in $\zeta$ and up to spatial total derivatives, with $R_{ij}$ and $R$ the Ricci tensor and the Ricci scalar of the spatial metric.
The volume term gives the factor $\mathrm{e}^{3\zeta}$, and its functional derivative is the leading term $-6Ha^3\mathrm{e}^{3\zeta}$ of the momentum.
The curvature term gives the gradient term in Eq.~\eqref{eq:B} after an integration by parts.
Both of these first two terms in Eq.~\eqref{eq:B} are exact non-perturbatively in $\zeta$ (at zeroth and second order in spatial gradients, respectively).
On the other hand, the four-derivative term is a spatial total derivative at quadratic order, and its cubic expansion gives the last term in Eq.~\eqref{eq:B}.
Equation~\eqref{eq:HJ} solves the Hamilton-Jacobi equation of the classical theory order by order in spatial gradients~\cite{Parry:1993mw,Ning:2023ybc}.
Reference~\cite{Ning:2023ybc} identified these boundary terms with the phase of the semiclassical Wheeler-DeWitt wavefunction, whose functional derivative gives the leading canonical momentum.
The functional $B$ is also the local phase of the late-time wavefunction~\cite{Maldacena:2002vr}.
This identification explains the form of $B$.
The results for our system operators use only Eq.~\eqref{eq:identity} and the fact that $B$ is a boundary term, so they rely neither on a semiclassical form of the wavefunction nor on the gradient expansion for environment modes near the horizon.
Only the renormalized momentum introduced in Sec.~\ref{sec:layers} takes its counterterms from the Hamilton-Jacobi functional.

What Eq.~\eqref{eq:identity} adds to Ref.~\cite{Ning:2023ybc} is that, as a second-order operator identity, $\hat\pi_o - \delta B/\delta\zeta$ equals $2a^3\epsilon\dot{\hat\zeta}$ plus the quadratic term $\epsilon\,Q$, with no other quadratic term at zeroth order in $\epsilon$ for scalar perturbations.
Physically, the Hamiltonian constraint fixes the extrinsic curvature trace at zeroth order in $\epsilon$ purely in terms of $\zeta$ and its spatial gradients, so the lapse cancels $\dot\zeta$ from the momentum.
At this order the canonical momentum therefore carries no information beyond $\zeta$ itself.
This reflects the fact that $\zeta$ is a pure gauge mode in exact de Sitter space.
With tensor modes $\gamma_{ij}$ in the spatial metric, the momentum also contains terms of zeroth order in $\epsilon$ quadratic in the tensor modes and their time derivatives, from the curvature and the shear in Eq.~\eqref{eq:pi-from-K}.
In the squeezed limit, their contribution to the effective cubic coefficient in Sec.~\ref{sec:kernel} cancels the dilatation of the Gaussian coefficient of the short tensor modes exactly, so the short tensor modes do not contribute to the decoherence parameter at leading order in $\epsilon$ (order $\mathcal{P}_\zeta(aH/k)^3$).

Two consequences follow directly.
First, the boundary contribution depends only on the field, and the commutator of $\epsilon\,\hat Q_{-\mathbf{k}}$ with $\hat\zeta_{\mathbf{k}}$ leaves only the homogeneous modes of $\zeta$ and $\dot\zeta$, which belong to the background.
The commutator with $\epsilon\,\hat Q_{\mathbf{k}}$ leaves the environment mode at $2\mathbf{k}$, whose contribution is negligible in the infinite-volume limit.
The difference between $\hat\pi_o$ and $2a^3\epsilon\dot{\hat\zeta}$ therefore commutes with $\hat\zeta_{\mathbf{k}}$, and the commutator in Eq.~\eqref{eq:Peff} satisfies, to second order in perturbations, the canonical relation
\begin{equation}
\left[\hat\zeta_{\mathbf{k}},\,2a^3\epsilon\dot{\hat\zeta}_{-\mathbf{k}}\right]' = \left[\hat\zeta_{\mathbf{k}},\,\hat\pi_{o,-\mathbf{k}}\right]' = \mathrm{i}.
\label{eq:CCR}
\end{equation}
Second, since $B$ enters the wavefunction only as a phase, it drops out of every correlator of the field and its time derivative, in agreement with Refs.~\cite{Braglia:2024zsl,Ema:2026gat}.
In particular, the one-loop boundary-term correction computed in Ref.~\cite{Sou:2022nsd} belongs to $\langle\hat\pi_o\hat\pi_o\rangle$ and not to $\langle\dot{\hat\zeta}\dot{\hat\zeta}\rangle$.

%=====================================================================
\section{\texorpdfstring{Purity of $(\hat\zeta_{\mathbf{k}},\dot{\hat\zeta}_{\mathbf{k}})$ in slow roll}{Purity of (zeta, zetadot) in slow roll}}
\label{sec:result}
%=====================================================================

We now compute the purity of the field and its time derivative at one loop in the squeezed limit $k\ll q$.
Following Ref.~\cite{Sano:2025ird}, we first take the environment to consist of modes in the band $k<q<\lambda aH$, with $\lambda = 1$ defining the reference environment $k<q<aH$.
We evaluate the effective cubic coefficient by two independent approaches, labeled (o) and (n) after their starting variables: the momentum $\pi_o$ and the redefined field $\zeta_n$ of Ref.~\cite{Maldacena:2002vr}.
Section~\ref{sec:kernel} derives this coefficient, Secs.~\ref{sec:horizon-cutoff} and~\ref{sec:time-average} evaluate the leading term of the decoherence parameter for two short-distance definitions of the system operators, Sec.~\ref{sec:IR-log} derives the contribution of environment modes longer than the system mode, and Sec.~\ref{sec:full-band} combines the two.

\subsection{Effective cubic coefficient}
\label{sec:kernel}

\paragraph{Approach (o).}
We begin with the canonical momentum $\hat\pi_o$ and apply Eq.~\eqref{eq:lemma} with $\hat Y_{\mathbf{k}} = 2a^3\epsilon\dot{\hat\zeta}_{\mathbf{k}}$.
By Eq.~\eqref{eq:identity}, this momentum differs from $\hat\pi_o$ by $-\delta B/\delta\zeta - \epsilon\,Q$ at leading order in $\epsilon$.
Here the quadratic part of $B$ performs a linear symplectic transformation within the system sector that removes the boundary part of $\psi_2$ and leaves the purity unchanged, while the quadratic environment operator in Eq.~\eqref{eq:lemma} is $\hat G = -\delta B^{(3)}/\delta\zeta - \epsilon\,Q$.
With the squeezed-limit Ward identity of spatial dilatations~\cite{Maldacena:2002vr,Sano:2025ird} in the form given by Ref.~\cite{Pimentel:2013gza}, the boundary contributions to the cubic coefficient and to the kernel of $\hat G$ cancel term by term, including the volume term responsible for the $a^6$ growth, as shown in Appendix~\ref{app:constraints}.
By construction, our system operators are unaffected by arbitrary boundary terms added to the action.
What is nontrivial here is that the second-order constraints in Eq.~\eqref{eq:identity} leave no other difference at zeroth order in $\epsilon$ between the two momenta, so the entire boundary contribution of the gravitational action at this order cancels out.
What remains is
\begin{equation}
\psi_3^{\rm eff}(-\mathbf{k},\mathbf{q},\mathbf{p}) = (3-q\partial_q)A_q + 2\mathrm{i}\epsilon\,\mathscr{Q}(\mathbf{q},\mathbf{p}) ,
\label{eq:route-o}
\end{equation}
where $\mathscr{Q}(\mathbf{q},\mathbf{p})$ is the squeezed-limit Fourier kernel of $Q$, Eq.~\eqref{eq:Q-kernel}.
The first term alone leads to the bulk term in Ref.~\cite{Sano:2025ird}, which corresponds to the phase-subtracted momentum $\hat\pi_o - \delta B/\delta\zeta$.
The second term is of the same order in $\epsilon$ and cannot be dropped.

\paragraph{Approach (n).}
The field redefinition of Ref.~\cite{Maldacena:2002vr},
\begin{equation}
\begin{aligned}
\zeta &= \zeta_n + f,
\\
f &= \frac{\eta}{4}\zeta^2 + \frac{\zeta\dot\zeta}{H} - \frac{(\partial\zeta)^2 - \partial^{-2}\partial_i\partial_j(\partial_i\zeta\partial_j\zeta)}{4a^2H^2} + \dots,
\end{aligned}
\label{eq:f}
\end{equation}
with $\eta \equiv \dot\epsilon/(\epsilon H)$, brings the cubic action to second order in $\epsilon$ up to boundary terms~\cite{Maldacena:2002vr,Arroja:2011yj,Burrage:2011hd}.
To this order, $\zeta_n$ is the inflaton fluctuation in spatially flat gauge, $\zeta_n = -(H/\dot\phi)\,\delta\phi$, and Eq.~\eqref{eq:f} is the second-order gauge transformation relating spatially flat and comoving gauges~\cite{Maldacena:2002vr}.
In canonical quantization in spatially flat gauge, $\hat\zeta_n$ is the fundamental dynamical field with a cubic interaction of order $\epsilon^2$, and Eq.~\eqref{eq:f} defines $\hat\zeta$, and hence its time derivative, as a composite operator at every time.
As for Eq.~\eqref{eq:identity}, any operator-ordering ambiguity in $f$ shifts the field only by a c-number at zero wavenumber and does not affect the modes considered here.
Exact agreement with approach (o) below provides an independent cross-check of this operator relation.
Writing $2a^3\epsilon\dot{\hat\zeta} = \hat\pi_n + z^2\hat f'$, the conformal-time derivative of $\hat f$ acts both on the kernel $\mathscr{F}$ and on the environment fields through $\hat\pi_{n,\mathbf{q}}\Psi_0 = \mathrm{i}A_q\hat\zeta_{n,\mathbf{q}}\Psi_0$.
Equation~\eqref{eq:lemma}, applied to the canonical variables of $\zeta_n$, therefore gives
\begin{equation}
\psi_3^{\rm eff}(-\mathbf{k},\mathbf{q},\mathbf{p}) = 2(A_q + A_{p})\,\mathscr{F}(\mathbf{q},\mathbf{p}) - 2\mathrm{i}z^2\,\mathscr{F}'(\mathbf{q},\mathbf{p}) + \mathcal{O}(\epsilon^2),
\label{eq:route-n}
\end{equation}
where $\mathscr{F}$ is the kernel of $f$, Eq.~\eqref{eq:F-kernel}.
In the squeezed limit, the term $-2A_k\mathscr{F}$ is suppressed by $(k/q)^2$, and the $\eta\zeta^2$ term of $f$ contributes only at second order in slow roll.

\paragraph{Result.}
The two approaches agree identically,
\begin{equation}
\psi_3^{\rm eff}(-\mathbf{k},\mathbf{q},\mathbf{p}) = -\frac{2\epsilon a^3Hx^2\,n(x,\mu)}{(1+\mathrm{i}x)^2},
\label{eq:psi3-result}
\end{equation}
with $x \equiv q/(aH)$, $\mu \equiv \mathbf{k}\cdot\mathbf{q}/(qk)$, and $n(x,\mu)$ the cubic polynomial in Eq.~\eqref{eq:n-poly}.
This agreement provides a nontrivial check: approach (o) relies on the Ward identity and the second-order constraints, while approach (n) uses neither.

\subsection{Sharp momentum cutoff}
\label{sec:horizon-cutoff}

We first evaluate Eq.~\eqref{eq:lemma} with the sharp upper cutoff $q<\lambda aH$ on the environment band introduced above.
To leading order in $k/(aH)$, the momentum integral in Eq.~\eqref{eq:lemma} comes from modes with $q\gg k$ and receives most of its contribution from modes near the ultraviolet (UV) cutoff, where the squeezed result~\eqref{eq:psi3-result} applies and the two environment spectra coincide.
Here the system momentum is the time derivative of the full field operator, and the cutoff restricts the environment band afterward at each time.
Truncating the field operator to the band before differentiating would instead introduce an extra contribution localized at the moving edge of the band.
Since the integrand remains finite at small $x$, the non-squeezed region $q \sim k$, of width of order $k/(aH)$ in $x$, contributes only at subleading order, as shown in Sec.~\ref{sec:full-band}.
Since the power spectrum is given by
\begin{equation}
P_q = \frac{H^2(1+x^2)}{4\epsilon q^3},
\end{equation}
we obtain the leading decoherence parameter
\begin{equation}
\begin{aligned}
&\boxed{\;\Delta_k = I(\lambda)\,\mathcal{P}_\zeta\left(\frac{aH}{k}\right)^3 + \mathcal{O}\!\left(\mathcal{P}_\zeta\left(\frac{aH}{k}\right)^2\right),\;}
\\
&I(\lambda) = \frac{4\lambda^7}{105} + \frac{52\lambda^5}{25} + \frac{122\lambda^3}{15} + \frac{164\lambda}{15},
\qquad
I(1) = \frac{11122}{525}\simeq 21.2,
\end{aligned}
\label{eq:Delta-result}
\end{equation}
where we work at leading order in slow roll (omitting relative corrections of order $\epsilon$ and $\eta$).
Since the leading term is proportional to $P_k(aH)^3$, its ratio to $P_k$ is the Fourier transform of a contact term proportional to $(aH)^3\delta^3(\mathbf{x}-\mathbf{y})$.
This UV sensitivity arises because the field and its time derivative are composite operators, containing products of fields at coincident points through $f$.
Without a short-distance regulator, subhorizon vacuum fluctuations, for which $|n|^2\propto x^6$, make the two-point correlation functions of such composite operators UV divergent, as reflected by the $\lambda^7$ growth of $I(\lambda)$.
A finite purity therefore requires a short-distance definition of the system operators, such as the momentum cutoff or the smooth time average in Sec.~\ref{sec:time-average}.
Accordingly, $\lambda$ is part of that definition rather than an approximation to be removed, while only infrared (IR) contributions from $q < k$ remain independent of it, which we discuss in Sec.~\ref{sec:IR-log}.
Reference~\cite{Burgess:2025dwm} expects the leading decoherence to be UV finite, because dynamical UV divergences can be absorbed into counterterms in the action.
Here, by contrast, the divergence arises from the composite nature of the system operators rather than from the dynamics, and therefore is not absorbed into any coupling.
A similar situation arises for entanglement in quantum field theory.
The entanglement entropy of a spatial region is UV divergent and depends on the regulator~\cite{Bombelli:1986rw,Srednicki:1993im}, while the mutual information between two separated regions is finite~\cite{Casini:2004bw}.
An analogous pattern appears in momentum space: the leading perturbative entanglement between modes below a scale and all modes above it can diverge, while the mutual information between two bounded momentum bands can remain finite at leading order~\cite{Balasubramanian:2011wt}.
Once the environment band is specified, the decoherence parameter behaves like the latter, and the cutoff selects the band in the way a region selects a subsystem.

\begin{figure}[tbp]
\centering
\includegraphics[width=0.95\textwidth]{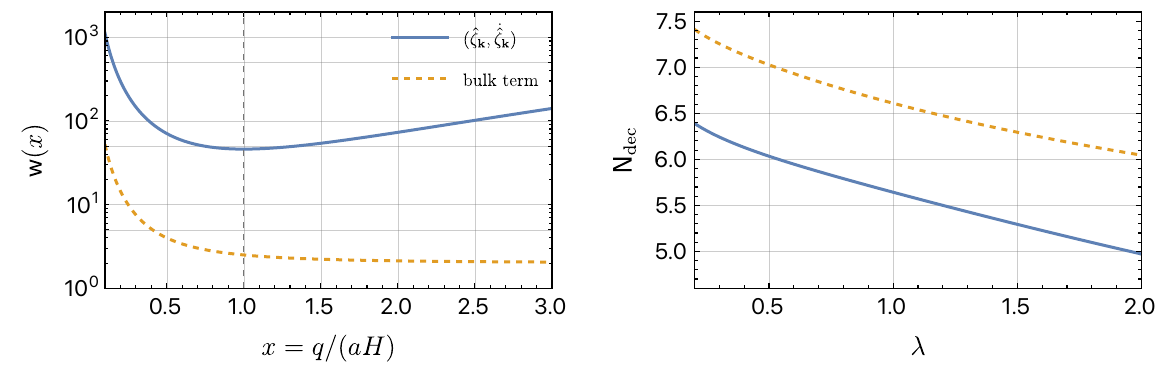}
\caption{Left: mode weight $\mathsf{w}(x)$ in Eq.~\eqref{eq:mode-weight} as a function of the environment wavenumber $x$, for $(\hat\zeta_{\mathbf{k}},\dot{\hat\zeta}_{\mathbf{k}})$ (solid) and for the phase-subtracted momentum $\hat\pi_o - \delta B/\delta\zeta$, which is the bulk term in Ref.~\cite{Sano:2025ird} (dashed).
The horizon crossing is at $x = 1$.
Right: number of e-folds after horizon crossing at which $\Delta_k = 1$, versus the environment cutoff $q<\lambda aH$, for $\mathcal{P}_\zeta = 2.1\times10^{-9}$.
Both panels are computed at leading order in $k/q$ and in $\epsilon$, with de Sitter mode functions.}
\label{fig:integrand}
\end{figure}

To see why $\lambda = 1$ is a natural cutoff for our system operators, we rewrite the leading term of Eq.~\eqref{eq:Delta-result} as an integral over fixed comoving wavenumbers,
\begin{equation}
\Delta_k \simeq \frac{\mathcal{P}_\zeta}{k^3}\int_k^{\lambda aH}\!q^2\,\mathrm{d}q\;\mathsf{w}(x),
\qquad
\mathsf{w}(x) \equiv \left.x^{-2}\frac{\mathrm{d}I}{\mathrm{d}\lambda}\right|_{\lambda=x} = \frac{4}{15}x^4 + \frac{52}{5}x^2 + \frac{122}{5} + \frac{164}{15}x^{-2},
\label{eq:mode-weight}
\end{equation}
where $x$ decreases as the Universe expands.
This weight captures the entire time dependence of the contribution of a single environment mode to the decoherence parameter.
Its derivative factorizes as
\begin{equation}
\frac{\mathrm{d}\mathsf{w}}{\mathrm{d}x} = \frac{8}{15x^3}\left(x^2 - 1\right)\left(2x^4 + 41x^2 + 41\right),
\end{equation}
whose sign is fixed by $x^2 - 1$.
As the Universe expands, the weight therefore falls while the mode is inside the horizon, reaches its minimum at horizon crossing, and then grows after that, as shown in the left panel of Fig.~\ref{fig:integrand}.
The contribution of a subhorizon mode to the entanglement with the system mode thus does not accumulate over time, and $\lambda = 1$ places the UV cutoff of the environment precisely where each mode's contribution begins to grow.
This makes $\lambda = 1$ a natural reference scale rather than a sharp physical boundary, because modes just inside the horizon still contribute at the same order.
IR modes with $q < k$ are analyzed in Sec.~\ref{sec:IR-log}.

For comparison, the bulk term in Ref.~\cite{Sano:2025ird} evaluated with exact de Sitter mode functions gives
\begin{equation}
I_{\rm bulk}(\lambda) = \frac{2\lambda^3}{3} + \frac{\lambda}{2},
\qquad
I_{\rm bulk}(1) = \frac{7}{6} \simeq 1.17.
\label{eq:I-bulk}
\end{equation}

With $\mathsf{N} \equiv \ln(aH/k)$ the number of e-folds after horizon crossing, we define the decoherence time $\mathsf{N}_{\rm dec}$ as the first time at which the one-loop decoherence parameter reaches unity, where $\mathscr{P}_{\rm eff} = 1/2$.
It serves to compare choices of system operators.
The correlators entering the purity remain perturbative beyond this point, since the decoherence parameter measures the noise against the variance $1/(4P_k)$ of the momentum at fixed field value rather than against the correlators themselves.
Only the identification of $\mathscr{P}_{\rm eff}$ with the purity of a reduced density matrix rests on the one-loop expansion.
Given $\mathcal{P}_\zeta = 2.1\times10^{-9}$~\cite{Planck:2018vyg}, we find $\mathsf{N}_{\rm dec} = 5.64$ with $\lambda = 1$, compared with $\mathsf{N}_{\rm dec} = 6.61$ for the bulk term~\eqref{eq:I-bulk} with scalar environment modes only.
Tensor environment modes leave Eq.~\eqref{eq:Delta-result} unchanged at leading order in $\epsilon$ and are discussed in Sec.~\ref{sec:layers}.
Since the decoherence parameter grows as $\mathrm{e}^{3\mathsf{N}}$, the decoherence time depends only logarithmically on $\lambda$.
When the environment includes only modes at least a hundred times longer than the horizon ($\lambda=0.01$), the decoherence time shifts to $7.40$.
Figure~\ref{fig:integrand} shows this dependence for $0.2\le\lambda\le2$.

\subsection{Time resolution}
\label{sec:time-average}

The sharp momentum cutoff used in Sec.~\ref{sec:horizon-cutoff} is a convenient regulator, but a physical measurement has finite time resolution rather than a hard boundary in momentum space.
Following Ref.~\cite{Sano:2025ird}, we therefore consider an alternative short-distance definition of the system operators by averaging the field and the momentum $2a^3\epsilon\dot{\hat\zeta}_{\mathbf{k}}$ with a smooth time window function $W(\tau;\tau_c)$.
Unlike at a single time, rescaling the time derivative by a function of time before the average changes the averaged operator, so this normalization is part of the definition.
This window function is localized around a reference conformal time $\tau_c$ and normalized to $\int\mathrm{d}\tau\,W(\tau;\tau_c) = 1$, allowing the environment integral to extend over all shorter modes without a sharp cutoff.
The expression in Ref.~\cite{Sano:2025ird} for the time-averaged purity carries over directly to our system operators, with the effective cubic coefficient in place of $\psi_3$, giving the averaged decoherence parameter
\begin{equation}
\begin{aligned}
\bar\Delta_k(\tau_c) &\simeq \bar I\,\mathcal{P}_\zeta\left(\frac{\langle a\rangle_W(\tau_c)\,H}{k}\right)^3,
\\
\bar I &= \frac14\left(\frac{a(\tau_c)}{\langle a\rangle_W(\tau_c)}\right)^3\int_0^\infty\mathrm{d} x_c\int_{-1}^{1}\mathrm{d}\mu\,\big|\bar n(x_c,\mu)\big|^2,
\end{aligned}
\label{eq:Ibar}
\end{equation}
where $a_c \equiv a(\tau_c)$ and $x_c \equiv q/(a_c H) = -q\tau_c$ are evaluated at the reference time, and $\langle\cdots\rangle_W(\tau_c) \equiv \int\mathrm{d}\tau\,W(\tau;\tau_c)\,(\cdots)$ denotes the average over the window.
The window-averaged kernel is
\begin{equation}
\bar n(x_c,\mu) \equiv x_c\left\langle\mathrm{e}^{-2\mathrm{i}(x-x_c)}\,\frac{n(x,\mu)}{x}\right\rangle_W\!(\tau_c) = x_c\int\mathrm{d}\tau\,W(\tau;\tau_c)\,\mathrm{e}^{-2\mathrm{i}[x(\tau)-x_c]}\,\frac{n(x(\tau),\mu)}{x(\tau)},
\label{eq:nbar}
\end{equation}
with $x(\tau) = -q\tau$ and $n(x,\mu)$ given in Eq.~\eqref{eq:n-poly}.
In Eq.~\eqref{eq:Ibar}, we normalize the averaged decoherence parameter by the window-averaged scale factor rather than by $a_c$.
Since the effective cubic coefficient of an environment mode well outside the horizon grows linearly in $a$, this normalization makes the contribution of such modes independent of the window, so that the window dependence comes only from modes near and inside the horizon.
For a delta-function window, with the integral cut off at $x_c=\lambda$, $\bar I$ reduces to $I(\lambda)$.
Moreover, in the variables of approach (n), no interaction enters at leading order in $\epsilon$, so a direct evaluation of the time-averaged correlators reproduces Eq.~\eqref{eq:Ibar} without the approximations made in Ref.~\cite{Sano:2025ird}, up to corrections of relative order $(k/aH)^2$.

If the decoherence parameter were controlled purely by horizon-scale physics, a smooth window much shorter than a Hubble time ($s \equiv \delta\tau/|\tau_c| \ll 1$) would filter out high-frequency subhorizon fluctuations while leaving the coefficient on a resolution-independent plateau.
To test this, we evaluate the coefficient for a narrow Gaussian window in conformal time and obtain
\begin{equation}
\bar I \simeq \frac{\sqrt{\pi}}{512}\,s^{-7},
\label{eq:Ibar-s}
\end{equation}
compared with $(\sqrt{\pi}/16)\,s^{-3}$ for the bulk term in Ref.~\cite{Sano:2025ird}.
These leading behaviors do not depend on the choice of reference time, and the coefficient exhibits no plateau as the window narrows: the $\lambda^7$ scaling of the sharp cutoff becomes $s^{-7}$.
Convergence also imposes a stricter smoothness requirement on the window function.
Since the integrand grows as $x^6$ inside the horizon, the Fourier transform of the window function at the conjugate frequency $\omega = 2q$ must decay faster than $\omega^{-7/2}$, while the bulk term requires decay faster than $\omega^{-3/2}$.
A window function with a discontinuous second derivative, such as a Hann window, therefore yields a decoherence parameter that grows linearly with the UV cutoff.

\begin{figure}[tbp]
\centering
\includegraphics[width=0.85\textwidth]{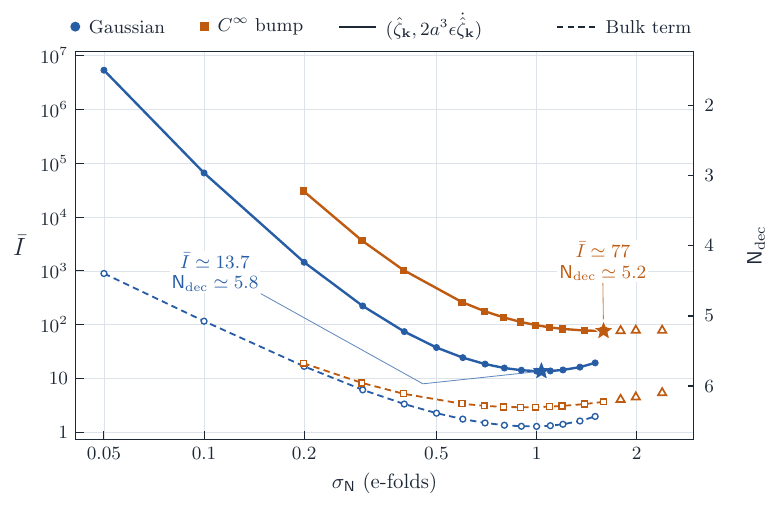}
\caption{Dependence of $\bar I$ in Eq.~\eqref{eq:Ibar} on the root-mean-square width $\sigma_{\mathsf{N}}$, in e-folds, of the time windows in Eq.~\eqref{eq:windows}, with $\sigma_{\mathsf{N}}\simeq0.40\,h$ for the bump window.
The solid curves use the window averages of $\hat\zeta_{\mathbf{k}}$ and $2a^3\epsilon\dot{\hat\zeta}_{\mathbf{k}}$, and the dashed curves show the bulk term of Ref.~\cite{Sano:2025ird}.
Stars mark the estimated minima of the solid curves.
The coefficients there differ by a factor of $5.6$, yet the corresponding decoherence times differ by only $0.57$ e-folds.
The right axis gives $\mathsf{N}_{\rm dec}=\ln(\langle a\rangle_W H/k)$ at $\bar\Delta_k=1$ for $\mathcal{P}_\zeta=2.1\times10^{-9}$.
Open triangles give lower bounds on $\bar I$ from integration up to $x_c=600$.
All curves use de Sitter mode functions at leading order in $k/q$ and $\epsilon$.}
\label{fig:window}
\end{figure}

When the window width is increased to order one e-fold, high-frequency subhorizon fluctuations are suppressed and the coefficient attains a minimum as a function of the width, as shown in Fig.~\ref{fig:window}.
We evaluate it for two infinitely differentiable windows parameterized by the e-fold displacement $u \equiv \ln(\tau_c/\tau)$,
\begin{equation}
\begin{aligned}
W_{\rm G}(\tau;\tau_c)\,\mathrm{d}\tau &= \frac{1}{\sqrt{2\pi}\,\sigma_{\mathsf{N}}}\,\exp\!\left(-\frac{u^2}{2\sigma_{\mathsf{N}}^2}\right)\mathrm{d}u, \\
W_{\rm C}(\tau;\tau_c)\,\mathrm{d}\tau &\propto
\begin{cases}
\exp\!\left(-\dfrac{1}{1 - u^2/h^2}\right)\mathrm{d}u, & |u| < h, \\
0, & |u| \ge h,
\end{cases}
\end{aligned}
\label{eq:windows}
\end{equation}
a Gaussian window of standard deviation $\sigma_{\mathsf{N}}$ and a standard bump window supported on $|u| < h$, both normalized as above.
With time measured by $\langle a\rangle_W$, Eq.~\eqref{eq:Ibar} gives $\mathsf{N}_{\rm dec} \simeq -(1/3)\ln(\mathcal{P}_\zeta\bar I)$.
At the estimated minima of the coefficient, the Gaussian and bump windows give decoherence times of about $5.8$ and $5.2$ e-folds, both within the range $5.0$ to $6.0$ of the sharp cutoff for $1/2\le\lambda\le2$.
This agreement applies to the window widths that maximize the decoherence time for each shape.
For the bump window, the minimum lies at $h\simeq4$, so the system mode must remain outside the horizon throughout the eight e-folds of support.
At the decoherence time, this support begins about $0.1$ e-folds after horizon crossing and carries less than $2\%$ of its weight in the first e-fold.
The minimum of the coefficient itself, however, is sensitive to the window shape.

\subsection{The infrared logarithm}
\label{sec:IR-log}

For a physical environment cutoff or finite time resolution as in Secs.~\ref{sec:horizon-cutoff} and~\ref{sec:time-average}, the leading term is a finite, positive contribution that comes mostly from modes near the UV cutoff or inside the horizon, and its coefficient depends on that short-distance definition.
If instead power-law UV divergences are removed from the correlators of the system operators (for instance, in dimensional regularization or by subtracting their contact terms), this contact term vanishes.
No UV logarithm appears at leading order in Eq.~\eqref{eq:mode-weight}, and the subleading UV logarithm decays outside the horizon, as we note in Sec.~\ref{sec:full-band}.
The only growing contribution outside the horizon that is independent of the short-distance definition therefore comes from environment modes longer than the system mode.

To derive this contribution from the metric~\eqref{eq:metric}, we split $\zeta = \zeta_L + \zeta_S$, where $\zeta_L$ is the sum of long-wavelength environment modes with $q_{\min} < q < k$.
Across the system wavelength, both the spatial gradient and the time derivative of $\zeta_L$ are negligible compared with those of $\zeta_S$, so the long modes drop out of the first-order lapse and shift~\eqref{eq:N-Ni-first}.
In the spatial metric, the long background therefore acts as a uniform rescaling of the scale factor, $a \to a_{\rm eff} = a\,\mathrm{e}^{\zeta_L}$, with $H$ fixed.
Outside the horizon, $\dot\zeta_{\mathbf{k}} \simeq -H(k/aH)^2\zeta_{\mathbf{k}}$.
Expanding $a_{\rm eff}^{-2}$ to first order in $\zeta_L$ shifts the time derivative at fixed field value and adds a noise term to the system momentum,
\begin{equation}
\delta\dot{\hat\zeta}_{\mathbf{k}} = 2H\left(\frac{k}{aH}\right)^2\hat\zeta_L\hat\zeta_{\mathbf{k}},
\qquad
\hat G_{\mathbf{k}}^{\rm IR} = 2a^3\epsilon\,\delta\dot{\hat\zeta}_{\mathbf{k}} = \frac{4\epsilon a k^2}{H}\,\hat\zeta_L\hat\zeta_{\mathbf{k}},
\label{eq:G-IR}
\end{equation}
which in Fourier space is a convolution over the long modes.
At leading order in slow roll, intrinsic non-Gaussianity is suppressed, so we evaluate its correlators in the Gaussian state $\Psi_0$.
In this state the long modes have zero expectation value and are uncorrelated with the system mode, so the cross-correlation of the noise term with the field vanishes and Eq.~\eqref{eq:Delta-noise} still applies.
The two-point function of the noise term is
\begin{equation}
\langle\hat G_{\mathbf{k}}^{\rm IR}\hat G_{-\mathbf{k}}^{\rm IR}\rangle' = \left(\frac{4\epsilon a k^2}{H}\right)^2\langle\zeta_L^2\rangle\,P_k.
\end{equation}
With the slow-roll power spectrum $\mathcal{P}_\zeta(q) = \mathcal{P}_\zeta(k)\,(q/k)^{n_s-1}$, where the scalar spectral index satisfies $n_s - 1 = -2\epsilon - \eta$, the long-mode two-point function is
\begin{equation}
\begin{aligned}
\langle\zeta_L^2\rangle
&= \int_{q_{\min}}^k\frac{\mathrm{d}q}{q}\,\mathcal{P}_\zeta(q)
= \mathcal{P}_\zeta(k)\,\frac{(k/q_{\min})^{1-n_s} - 1}{1 - n_s}
\\
&= \mathcal{P}_\zeta(k)\ln\frac{k}{q_{\min}}\left[1 + \frac{1-n_s}{2}\ln\frac{k}{q_{\min}} + \dots\right],
\end{aligned}
\end{equation}
which reduces to $\mathcal{P}_\zeta\ln(k/q_{\min})$ at leading order provided $(1 - n_s)\ln(k/q_{\min}) \ll 1$.
With $P_k \simeq H^2/(4\epsilon k^3)$, Eq.~\eqref{eq:Delta-noise} then gives
\begin{equation}
\Delta_k^{\rm IR} \simeq 4\langle\zeta_L^2\rangle\left(\frac{aH}{k}\right)^2 = 4\,\mathcal{P}_\zeta\left(\frac{aH}{k}\right)^2\ln\frac{k}{q_{\min}}.
\label{eq:IR-log}
\end{equation}

The same coefficient follows directly from the one-loop integral~\eqref{eq:lemma} in approach (n) for a general triangle, with the $-2A_k\mathscr{F}$ term restored in Eq.~\eqref{eq:route-n}.
In the IR corner $q \ll k$ (where $p \simeq k$), we have
\begin{equation}
\mathscr{F} \simeq -\frac{1}{2}\left(\frac{k}{aH}\right)^2,
\qquad
A_q + A_p - A_k \simeq 0,
\qquad
\psi_3^{\rm eff} \simeq -2\mathrm{i}z^2\mathscr{F}' \simeq -\frac{4\mathrm{i}\epsilon a k^2}{H}.
\end{equation}
With $P_p \simeq P_k \simeq H^2/(4\epsilon k^3)$, the prefactor in Eq.~\eqref{eq:lemma} reduces to $2P_k P_p\,|\psi_3^{\rm eff}|^2 \simeq 2(aH/k)^2$.
Integrating $P_q$ over the long modes then gives half of Eq.~\eqref{eq:IR-log} from each of the two symmetric corners $q \ll k$ and $p \ll k$.
The coefficient $4$ is fixed by the $a^{-2}$ scaling of the time derivative outside the horizon and the logarithm by the scale invariance of the spectrum, and neither depends on how the system momentum is defined at short distances.

Logarithmic enhancements by the number of e-folds since the onset of inflation appeared earlier for the canonical momentum~\cite{Sou:2022nsd}, and Ref.~\cite{Sano:2025ird} removed this IR divergence by absorbing the long modes into geodesic coordinates.
That absorption applies to modes longer than the observer's patch, which act as a uniform rescaling within it.
On the other hand, modes with $k_L<q<k$, where $k_L$ is the inverse size of the patch, vary across the patch and therefore remain.
For a local observer the logarithm becomes $\ln(k/k_L)$.
More precisely, absorbing the patch-averaged background into geodesic coordinates acts as a spatial window of the patch size that filters out longer modes.
This construction absorbs only modes longer than the patch.
It differs from the frame of the last row of Table~\ref{tab:choices}, in which the environment modes shorter than the system mode are defined relative to the system mode itself, as discussed in Sec.~\ref{sec:choice-field} and Appendix~\ref{app:observer}.
Taking this spatial window to be sharp in momentum, and keeping the part of the $(aH/k)^2$ term that comes from modes with $q \sim k$, the IR contribution in Eq.~\eqref{eq:IR-log} becomes
\begin{equation}
\Delta_k^{\rm IR} = \mathcal{P}_\zeta\left(\frac{aH}{k}\right)^2\left[4\ln\frac{k}{k_L} - \frac{19}{3} + \mathcal{O}\left(\frac{k_L^2}{k^2}\right)\right],
\label{eq:IR-local}
\end{equation}
where the constant $-19/3$ comes from these modes and depends on the shape of the window.
As one contribution to the decoherence parameter, $\Delta_k^{\rm IR}$ need not be positive by itself and turns negative for $k/k_L < \mathrm{e}^{19/12} \simeq 4.9$.
Positivity holds for the total decoherence parameter.
Only for $k \gg k_L$ is the IR contribution dominated by the logarithm, whose coefficient does not depend on the short-distance definition.

Finally, for momenta of $\hat\zeta_{\mathbf{k}}$, the coefficient of the logarithm is fixed by how the chosen momentum scales with $a$: it is $4$ for the time derivative, from the factor $a_{\rm eff}^{-2}$, and $1$ for the phase-subtracted momentum, from a single factor $a_{\rm eff}$.
For the canonical momentum of $\zeta_n$, discussed in Sec.~\ref{sec:layers}, the cubic coupling and hence the coefficient are of order $\epsilon^2$.

\subsection{The full band}
\label{sec:full-band}

When the environment spans the full band $k_L < q < \lambda aH$, containing every mode in the patch up to the UV cutoff other than the system mode, the decoherence parameter is
\begin{equation}
\Delta_k = \mathcal{P}_\zeta\left[I(\lambda)\left(\frac{aH}{k}\right)^3 + \left(\frac{aH}{k}\right)^2\left(4\ln\frac{k}{k_L} + c(\lambda) + \mathcal{O}\left(\frac{k_L^2}{k^2}\right)\right) + \mathcal{O}\left(\frac{aH}{k}\right)\right].
\label{eq:Delta-full}
\end{equation}
The first term is the UV contribution in Eq.~\eqref{eq:Delta-result}, which comes mostly from modes near the UV cutoff and grows as a power of $\lambda$.
The logarithm comes from the IR modes, which act on the system mode as a dilatation, as shown in Eq.~\eqref{eq:IR-log}.
The coefficient $c(\lambda)$ receives contributions both from modes with $q \sim k$ and from modes near the UV cutoff.
The $\mathcal{O}(k_L^2/k^2)$ term depends on the shape of the spatial window, while the $\mathcal{O}(aH/k)$ term arises from the next non-vanishing order of the squeezed-limit expansion in $k/q$ and depends on $\lambda$.
The only logarithm arising from the UV region is $-2\mathcal{P}_\zeta(k/aH)^2\ln(\lambda aH/k)$, which decays outside the horizon.
Among the terms that grow outside the horizon, only the coefficient of the IR logarithm is independent of both the UV cutoff and the spatial window.

With both environment momenta below the cutoff and a sharp spatial window, $c(\lambda)$ evaluates to
\begin{equation}
c(\lambda) = -\frac{19}{3} - \left(\frac{\lambda^6}{24} + \frac{29\lambda^4}{12} + \frac{17\lambda^2}{3} + \frac{61}{24}\right),
\label{eq:c-lambda}
\end{equation}
so that $c(1) = -17$.
The second term in Eq.~\eqref{eq:c-lambda} comes from the thin shell at the boundary of the integration domain near the cutoff.
Since this shell has thickness of order $k$ and area proportional to $(\lambda aH)^2$, multiplying its phase-space volume by the $x^{-2}$ term of the mode weight produces the $\lambda$-independent constant $-61/24$ alongside the positive powers of $\lambda$.
In dimensional regularization, which sets power-law UV divergences to zero, neither $I(\lambda)$ nor the shell term arises, and Eq.~\eqref{eq:Delta-full} reduces to Eq.~\eqref{eq:IR-local} with $c(\lambda)$ replaced by $-19/3$ for a sharp spatial window.
For $\lambda = 1$, the IR contribution is smaller than the $(aH/k)^3$ term by a factor of order $k/aH$, so it is subdominant and does not set the decoherence time.
For $\mathcal{P}_\zeta = 2.1\times10^{-9}$, the full decoherence parameter~\eqref{eq:Delta-full} reaches unity $5.6$ e-folds after horizon crossing, while the IR contribution alone would reach unity only after $8.5$ to $9.5$ e-folds for $k_L/k$ between $10^{-3}$ and $0.1$.

%=====================================================================
\section{Two layers of the disagreement}
\label{sec:layers}
%=====================================================================

One-loop decoherence parameters reported in the literature for single-field slow-roll inflation span very different scalings, from the boundary-term-dominated $(\mathcal{P}_\zeta/\epsilon^2)(aH/k)^6$ growth in Refs.~\cite{Sou:2022nsd,Sano:2025ird}, to the bulk $\mathcal{P}_\zeta(aH/k)^3$ scaling in Ref.~\cite{Sano:2025ird} and Eq.~\eqref{eq:Delta-result}, down to the slow-roll-suppressed $\epsilon^2\mathcal{P}_\zeta(aH/k)^3$ or $(\epsilon+\eta)^2\mathcal{P}_\zeta(aH/k)^3$ in Refs.~\cite{Nelson:2016kjm,Burgess:2022nwu,Burgess:2025dwm}.
Apart from the truncation of the cubic vertices in Ref.~\cite{Nelson:2016kjm}, discussed in Sec.~\ref{sec:choice-field}, this disagreement has two layers: the choice of momentum and the choice of field variable.
Table~\ref{tab:choices} lists the decoherence parameter for six choices of system operators in the same quantum state: the first five span these two layers, and the last uses the local-observer frame.
The listed entries include only scalar environment modes.
Short tensor modes have the same mode functions, and their squeezed-limit kernels for the second, third, and fifth rows have the same form as the scalar ones, so the two helicities add twice the listed coefficients and these entries triple.
For our system operators, two short tensor modes contribute at order $\epsilon^2\mathcal{P}_\zeta(aH/k)^3$, and one short scalar with one short tensor mode at order $\epsilon\,\mathcal{P}_\zeta(aH/k)^3$, as shown in Appendix~\ref{app:constraints}.
The last row remains zero at order $\epsilon^2\mathcal{P}_\zeta(aH/k)^3$, since $\hat J$ generates the dressing of all short modes, as shown in Appendix~\ref{app:observer}, while one short scalar with one short tensor mode adds at most $\epsilon\,\mathcal{P}_\zeta(aH/k)^2$, as shown in Appendix~\ref{app:constraints}.
The rate in Ref.~\cite{Burgess:2022nwu} includes the tensor environment.

\begin{table}[tbp]
\centering
\begin{tabular}{clll}
\toprule
Row & System operators & $\Delta_k$ & Reference \\
\midrule
1 & $(\hat\zeta,\hat\pi_o)$ & $\propto (\mathcal{P}_\zeta/\epsilon^2)(aH/k)^6$ & \begin{tabular}[t]{@{}l@{}}Ref.~\cite{Sano:2025ird},\\ cf.\ Refs.~\cite{Sou:2022nsd,Ning:2023ybc}\end{tabular} \\
\midrule
2 & $(\hat\zeta,\hat\pi_o - \delta B/\delta\zeta)$ & $(7/6)\,\mathcal{P}_\zeta(aH/k)^3$ & \begin{tabular}[t]{@{}l@{}}This work,\\ kernel from Ref.~\cite{Sano:2025ird}\end{tabular} \\
\midrule
3 & $(\hat\zeta,\hat\pi_o - \delta S_{\rm ct}/\delta\zeta)$ & $(1/10)\,\mathcal{P}_\zeta(aH/k)^3$ & Sec.~\ref{sec:choice-momentum} \\
\midrule
4 & $(\hat\zeta,\dot{\hat\zeta})$ & $(11122/525)\,\mathcal{P}_\zeta(aH/k)^3$ & Eq.~\eqref{eq:Delta-result} \\
\midrule
5 & $(\hat\zeta_n,\hat\pi_n)$ & $(\epsilon^2/2)\,\mathcal{P}_\zeta(aH/k)^3$ & \begin{tabular}[t]{@{}l@{}}This work,\\ cf.\ Refs.~\cite{Burgess:2022nwu,Burgess:2025dwm}\end{tabular} \\
\midrule
6 & $(\hat\zeta_n,\hat\pi_n - \hat J)$ & $0$ & Appendix~\ref{app:observer} \\
\bottomrule
\end{tabular}
\caption{One-loop decoherence parameter of the superhorizon modes $\pm\mathbf{k}$ in slow roll for six choices of system operators, at leading order in $k/q$ and in $\epsilon$ (with constant $\epsilon$ in the last row), with a sharp environment cutoff $k<q<aH$ and scalar environment modes only.
The second row evaluates the bulk kernel of Ref.~\cite{Sano:2025ird} with exact de Sitter mode functions, and the third row subtracts the late-time divergent local counterterms $S_{\rm ct}$ in Eq.~\eqref{eq:Sct}.
The last row refers to short modes defined relative to the long mode, with the environment band defined on those modes as in Appendix~\ref{app:observer}.
Time averaging changes the numerical coefficients, as shown in Sec.~\ref{sec:time-average}, while the effect of tensor environment modes on each row is summarized in the text.}
\label{tab:choices}
\end{table}

\subsection{Choice of momentum}
\label{sec:choice-momentum}

The first layer of the disagreement is the choice of momentum, which separates the first four rows of Table~\ref{tab:choices}.

\paragraph{Row 1 to row 2: phase subtraction.}
The boundary functional $B$ is the local Hamilton-Jacobi functional~\cite{Parry:1993mw} and sets the local phase of the semiclassical Wheeler-DeWitt wavefunction~\cite{Ning:2023ybc}.
To pass from the first row to the second, one removes this phase by subtracting $B$ as in holographic renormalization~\cite{Papadimitriou:2010as}.
The result is the phase-subtracted momentum $\hat\pi_o - \delta B/\delta\zeta$, whose squeezed-limit decoherence parameter is the bulk term in Ref.~\cite{Sano:2025ird}.
Evaluated with exact de Sitter mode functions, its coefficient $7/6$ is the sum of the imaginary-part contribution $5(4-\pi)/4\simeq 1.07$ and the real-part contribution $I_{\rm Re}(1)$ in Eq.~\eqref{eq:IR-bound}.
Reference~\cite{Sano:2025ird} obtains the same imaginary part, while its real part gives a term proportional to $(1-n_s)^2$.
The $a^6$ term belongs to the operator $\hat\pi_o$, which contains the long-wavelength part of the local spatial volume element.
An observer who measures the field and its rate of change does not see it.
Since $B$ in Eq.~\eqref{eq:B} contains only scalar modes, the second row also receives a contribution of order $(\mathcal{P}_\zeta/\epsilon)(aH/k)^2$ from environments with one scalar and one tensor mode at $q\sim k$, which comes from the $\zeta\zeta\gamma$ term of the local Hamilton-Jacobi functional in Eq.~\eqref{eq:HJ}.

\paragraph{Row 2 to row 3: minimal holographic subtraction.}
The bulk kernel in Ref.~\cite{Sano:2025ird} still contains the $\mathcal{O}(\epsilon)$ part of the local phase.
Reference~\cite{Sano:2025ird} attributes the $1/\epsilon$ contribution in its bulk result to the cubic boundary terms of order $\epsilon$.
The local terms of the Hamilton-Jacobi functional that diverge at late times are
\begin{equation}
S_{\rm ct} = \int\mathrm{d}^3x\sqrt{h}\,\left[-2H + \frac{1-\epsilon}{2H}\,R\right],
\label{eq:Sct}
\end{equation}
to first order in $\epsilon$, in agreement with Refs.~\cite{Parry:1993mw,Ning:2023ybc}.
A minimal subtraction of only these terms from $\hat\pi_o$, in the sense of holographic renormalization~\cite{Papadimitriou:2010as}, gives the third row of Table~\ref{tab:choices} and
\begin{equation}
n_{\rm ren} = -\mathrm{i}x^2,
\qquad
I_{\rm ren}(\lambda) = \frac{\lambda^5}{10}
\end{equation}
in the normalization of Eq.~\eqref{eq:psi3-result}.
With $\lambda = 1$, this gives $\mathsf{N}_{\rm dec} \simeq 7.4$.
Environment modes well outside the horizon then decouple mode by mode, and the growth comes only from modes near the UV cutoff.
For a fixed comoving environment band $k<q<q_{\max}$, the decoherence parameter of these operators decays at late times as $a^{-2}$,
\begin{equation}
\Delta_k = \frac{1}{10}\,\mathcal{P}_\zeta\left(\frac{q_{\max}}{k}\right)^3\left(\frac{q_{\max}}{aH}\right)^2,
\end{equation}
while for our system operators and for the phase-subtracted momentum it grows as $a^2$, specifically $\Delta_k \simeq c\,\mathcal{P}_\zeta(q_{\max}/k)(aH/k)^2$ for $k\ll q_{\max}\ll aH$, with $c = 164/15$ and $1/2$, respectively.
This late-time decay for the renormalized momentum is consistent with Ref.~\cite{Sano:2025ird}, where the interaction between superhorizon long and short modes is turned off in geodesic coordinates.
This renormalized momentum is fixed only up to the subtraction scheme.
If one also subtracts a local term that vanishes mode by mode at late times, the coefficient becomes $2\lambda^7/7 + \lambda^9/18$.
This holographic renormalization of the momentum should be distinguished from the formal renormalization of correlators discussed in Secs.~\ref{sec:IR-log} and~\ref{sec:full-band}.
Subtracting $S_{\rm ct}$ removes the divergences of the action and phase at late times and fixed comoving momentum.
It redefines the system momentum and keeps the decoherence parameter positive.
The contact term remains, with a smaller cutoff-dependent coefficient.
By contrast, subtracting power-law UV divergences from the one-loop correlators removes the contact term altogether, leaving only the IR contribution in Eq.~\eqref{eq:IR-local}, at the cost of no longer representing a partial trace over a physical environment and no longer guaranteeing positivity.

\paragraph{Row 2 to row 4: removing $\epsilon\,Q$.}
The phase-subtracted momentum still differs from $2a^3\epsilon\dot{\hat\zeta}$ by the term $\epsilon\,Q$ in Eq.~\eqref{eq:identity}, which contains environment momenta near horizon crossing.
Indeed, at linear order Eq.~\eqref{eq:identity} gives $2a^3\epsilon\dot{\hat\zeta}_{\mathbf{q}} = \hat\pi_{o,\mathbf{q}} - \delta B/\delta\zeta_{-\mathbf{q}}$ for each environment mode, so every term of $Q$ that contains $\dot\zeta$ in Eq.~\eqref{eq:Q-realspace} contains environment momenta.
Once this term is removed, the second row becomes the fourth.
A functional of $\zeta$ alone cannot produce such a term, so no boundary term removes this difference.
Among the first four rows, only the fourth row refers to operators that do not depend on the choice of boundary terms in the action.

\subsection{Lower bound from the bispectrum}
\label{sec:bound}

The first three rows have the same real part of the effective cubic coefficient, fixed by the squeezed-limit Ward identity, and differ only by purely imaginary contributions from local phases.
In de Sitter space and at leading order in $k/q$, this Ward identity identifies $\psi_3^{\rm eff}$ in each of these rows as the e-fold derivative, at fixed $q$, of the quadratic environment wavefunction coefficient with the corresponding local phase included.
Consequently, the decoherence parameter equals $P_k$ times the quantum Fisher information per unit comoving volume of the environment state with respect to the number of e-folds.
This makes precise the statement of Ref.~\cite{Nelson:2016kjm} that the short modes act as a clock that records the local expansion set by the long mode.

The real part sets the squeezed bispectrum of $\zeta$, $-2\,\mathrm{Re}\,\psi_3\,P_kP_qP_{p}$.
This real part, $\mathrm{Re}\,\psi_3^{\rm eff} = 4\epsilon a^3Hx^5/(1+x^2)^2$, comes from the dilatation of the short-mode spectrum near horizon crossing and carries no slow-roll suppression.
It vanishes for $x\to0$, where only the slow-roll-suppressed tilt of the consistency relation remains.
Reference~\cite{DuasoPueyo:2024usw} computed the purity from the real part of $\psi_3$ for a local bispectrum and used it to bound $f_{\rm NL}^{\rm loc}$.
Any system momentum conjugate to the field that commutes with the environment field operators differs from $\hat\pi_o$ only by a functional of $\zeta$ alone, which corresponds to a phase of the wavefunction.
No such phase redefinition removes this real part, since a phase that depends on the field alone cancels on the diagonal of the density matrix~\cite{Sun:2026iqd}, from which the bispectrum is read off.
Since Eq.~\eqref{eq:lemma} integrates $|\psi_3^{\rm eff}|^2 \ge (\mathrm{Re}\,\psi_3^{\rm eff})^2$, at leading order in $k/(aH)$ every choice of system operators that consists of $\hat\zeta_{\mathbf{k}}$ and a momentum commuting with the comoving environment field operators has a decoherence parameter
\begin{equation}
\begin{aligned}
&\boxed{\;\Delta_k \ge I_{\rm Re}(\lambda)\,\mathcal{P}_\zeta\left(\frac{aH}{k}\right)^3\;},
\\
&I_{\rm Re}(\lambda) = \frac{2\lambda^3}{3} - 4\lambda + 5\arctan\lambda - \frac{\lambda}{1+\lambda^2},
\qquad
I_{\rm Re}(1) = \frac{5\pi}{4} - \frac{23}{6} \simeq 0.094,
\end{aligned}
\label{eq:IR-bound}
\end{equation}
derived in Appendix~\ref{app:constraints}.
The renormalized momentum of the third row, with $I_{\rm ren}(1) = 0.1$, exceeds this lower bound by less than $7\%$.
This class contains the first three rows of Table~\ref{tab:choices}.
The fourth row lies outside it, since $\epsilon\,Q$ contains environment momenta, and exceeds the bound.
The fifth and sixth rows use $\hat\zeta_n$ as the system field, and the sixth also redefines the environment modes, so their smaller values do not contradict the bound.

At any time, $A_q = -[A_{-q}]^*$ under the continuation $q\to-q$, as for contact terms~\cite{Goodhew:2020hob}, and the squeezed-limit Ward identity carries this property to $\psi_3$.
Hence the imaginary part of $\psi_3$ is a series of local terms proportional to $q^{2m}a^{3-2m}$, while its real part contains no local term, so the bound~\eqref{eq:IR-bound} is what remains of the decoherence parameter modulo local counterterms in the phase of the wavefunction.
The Taylor series about $x=0$ converges only for $q<aH$, and the additional subtraction mentioned above is its first term beyond $S_{\rm ct}$.
With these successive Taylor subtractions, the coefficient approaches the bound only for $\lambda<1$, as shown in Appendix~\ref{app:constraints}.
For any finite $\lambda$, however, $\mathrm{Im}\,\psi_3^{\rm eff}/x^4$ for the renormalized momentum is a continuous function of $x^2$ on $[0,\lambda^2]$.
By the Weierstrass approximation theorem, we can therefore approach the bound arbitrarily closely even for $\lambda\ge1$ by allowing the coefficients of the local subtractions to vary with the truncation order.

\subsection{Choice of field variable}
\label{sec:choice-field}

The second layer of the disagreement is the choice of field variable, that is, a physical choice of the gauge-invariant observable that defines the system.
The variable $\zeta$ is the curvature perturbation in comoving gauge, while $\zeta_n = -(H/\dot\phi)\,\delta\phi$ is the rescaled inflaton fluctuation in spatially flat gauge.
Both are gauge-invariant observables defined with different physical clocks~\cite{Giesel:2018opa}.
The second-order time shift that relates the two clocks is the term $\zeta\dot\zeta/H$ in the field redefinition~\cite{Maldacena:2002vr}.
Subsystems, and hence purities, depend on this choice~\cite{Nelson:2016kjm,AliAhmad:2021adn,Hoehn:2023ehz}.
References~\cite{Sou:2022nsd,Ning:2023ybc} already observed that the boundary terms differ between the two gauges and are slow-roll suppressed in spatially flat gauge.
They also noted that the decoherence rate depends on the choice of hypersurface.
In these variables, the cubic action of the scalar modes is of order $\epsilon^2$ up to boundary terms.
With $\hat\pi_n$ the canonical momentum of the bulk action, the decoherence parameter of $(\hat\zeta_n,\hat\pi_n)$ is smaller than that of our system operators by a factor of order $\epsilon^2$.
In the normalization of Eq.~\eqref{eq:psi3-result}, the squeezed-limit kernel of these operators is $n_n = \mathrm{i}\epsilon$, independent of $x$ and $\mu$.
The corresponding coefficient of $\mathcal{P}_\zeta(aH/k)^3$ is $\epsilon^2\lambda/2$, which gives the fifth row of Table~\ref{tab:choices} for $\lambda = 1$.
The integrand is flat in $x$, so the coefficient has no cutoff-independent part.
The vertex $a^3\epsilon\dot\eta\,\zeta_n^2\dot\zeta_n/2$ changes this kernel for superhorizon environment modes to
\begin{equation}
n_n = \mathrm{i}(\epsilon - \eta\eta_2),
\qquad
\eta_2 \equiv \frac{\dot\eta}{\eta H},
\end{equation}
which differs from $\mathrm{i}\epsilon$ at leading order when $\eta\,\eta_2\gtrsim\epsilon$.
Short tensor modes couple to $\zeta_n$ through the lapse with the same kernel and add twice the scalar coefficient, so the factor $\epsilon^2$ is unchanged.
Environments with one short scalar and one short tensor mode give the dominant contribution in Ref.~\cite{Burgess:2026jyc}.
In our environment band their kernel is proportional to $(k/q)^2$, so they grow only as $\epsilon\mathcal{P}_\zeta(aH/k)^2$ and dominate only during roughly the first $\ln(1/\epsilon)$ e-folds after horizon crossing.

In Refs.~\cite{Burgess:2022nwu,Burgess:2025dwm}, the variable called $\zeta$ is evolved with the cubic vertices of the action of $\zeta_n$~\cite{Maldacena:2002vr}, together with the canonical momentum of that action.
The system operators there accordingly correspond to $(\hat\zeta_n,\hat\pi_n)$, with a single cubic vertex retained in Ref.~\cite{Burgess:2022nwu}.
Within our environment band, this identification gives the value in the fifth row of Table~\ref{tab:choices}.
The scalar contribution in Ref.~\cite{Burgess:2025dwm} has the same scaling in $\epsilon$ and $aH/k$, with a regulator-dependent coefficient.
If one keeps $\zeta$ as the system while retaining only the two cubic vertices that do not freeze at late times, of order $\epsilon^2$ and $\epsilon\eta$~\cite{Nelson:2016kjm}, the $\mathcal{O}(\epsilon)$ terms are omitted and the decoherence parameter is of order $(\epsilon+\eta)^2\mathcal{P}_\zeta(aH/k)^3$.

Approach (n) shows that the leading part of the decoherence parameter, which carries no slow-roll suppression, arises entirely from the field redefinition~\eqref{eq:f} rather than from an interaction.
In the construction of Ref.~\cite{Maldacena:2002vr}, the two gauges are related by a time shift $T = -\zeta_n/H$ at linear order, and every second-order term of $f$ carries a factor of $T$.
The part of $f$ that couples the system to two environment modes therefore comes from $T$ on environment scales.
If instead the equal-time hypersurface is fixed by the inflaton smoothed on the system scale $k^{-1}$ while remaining spatially flat on shorter scales, the time shift vanishes on environment scales.
The system mode of the curvature perturbation on this hypersurface then agrees with that of $\zeta_n$ up to products of long modes, so the short-wavelength coupling in $f$ disappears and the decoherence parameter reduces to that of $(\hat\zeta_n,\hat\pi_n)$.
The factor $\epsilon^{-2}$ separates decoherence of the curvature perturbation in comoving gauge from decoherence of the inflaton fluctuation in spatially flat gauge.
This separation assumes that each choice of system operators is defined with a single clock, the momentum being the derivative of the field along the clock that defines the field.
If the clocks are mixed, for instance with the field $\hat\zeta_n$ and the momentum given by its derivative along the inflaton clock, the time shift re-enters the momentum.
An order-of-magnitude estimate then indicates that terms of first order in $\epsilon$ reappear in the kernel and the decoherence parameter loses its slow-roll suppression.

Within one choice of clock, the leading coefficient still depends on how the system observable is defined beyond linear order.
Consider the local family $\hat X_\alpha \equiv \hat\zeta_{\mathbf{k}} + \alpha\,(\hat\zeta^2)_{\mathbf{k}}$, with $\hat Y_\alpha \equiv 2a^3\epsilon\,\dot{\hat X}_\alpha$.
In approach (n) the redefinition shifts the kernel $\mathscr{F}$ by the constant $\alpha$, so that the polynomial in Eq.~\eqref{eq:n-poly} becomes $n - 4\mathrm{i}\alpha(1+\mathrm{i}x)$, and for the sharp cutoff $\lambda = 1$
\begin{equation}
I(1;\alpha) = \frac{11122}{525} - \frac{1304}{45}\,\alpha + \frac{32}{3}\,\alpha^2 .
\label{eq:I-c}
\end{equation}
Its minimum, about $1.50$ at $\alpha = 163/120$, is smaller than the value for $\zeta$ by more than an order of magnitude, as summarized in Table~\ref{tab:family}.
The growth $\Delta_k\propto\mathcal{P}_\zeta(aH/k)^3$ holds across the entire family, even as the coefficient varies by more than an order of magnitude.
The coefficient is therefore a property of the nonlinear definition of the observable, not of $\zeta$ alone.
With a smooth time average, the value of $\alpha$ that minimizes the coefficient remains of order unity and depends on both the shape and width of the window.
For narrow windows the $\alpha$-dependent terms grow only as $s^{-5}$ and cannot cancel the $s^{-7}$ growth of the short-window limit.

\paragraph{Frame of the short modes.}
A further choice is the frame in which the short modes are defined.
An observer who uses the long-wavelength inflaton as a clock and proper distances as rulers defines the short modes relative to the long mode, as in the gravitational algebras~\cite{Chen:2024rpx,Kudler-Flam:2024psh}.
The inflaton clock is the Goldstone boson of the time translations broken by the background~\cite{Cheung:2007st}, and operators dressed to such Goldstone fields are diffeomorphism invariant~\cite{Geng:2024dbl,Geng:2025bcb}.
Such short modes are dressed by the long mode~\cite{Donnelly:2015hta,Giddings:2019hjc}, so the system operators that commute with them are $\hat\zeta_n$ and $\hat\pi_n - \hat J$, as derived in Appendix~\ref{app:observer}.
Here $\hat J$ generates the combined time translation and spatial dilatation that the long mode induces on the short modes.
For a long mode frozen outside the horizon, the cubic coefficient of these operators vanishes at leading order in $k/q$ and in $\epsilon$, which gives the last row of Table~\ref{tab:choices}.
In particular, the vanishing of its real part reflects the fact that the leading squeezed bispectrum, fixed by the consistency relation, is not observable by a local observer~\cite{Tanaka:2011aj,Pajer:2013ana}.

\begin{table}[tbp]
\centering
\begin{tabular}{lccc}
\toprule
$\alpha$ & Observable & $I(1;\alpha)$ & $\mathsf{N}_{\rm dec}$ \\
\midrule
$-1$ & $(1-\mathrm{e}^{-2\zeta})/2$ & $60.8$ & $5.29$ \\
$0$ & $\zeta$ & $21.2$ & $5.64$ \\
$1$ & $(\mathrm{e}^{2\zeta}-1)/2$ & $2.87$ & $6.31$ \\
$163/120$ & $\zeta + (163/120)\,\zeta^2$ & $1.50$ & $6.52$ \\
$3/2$ & $(\mathrm{e}^{3\zeta}-1)/3$ & $1.72$ & $6.48$ \\
\bottomrule
\end{tabular}
\caption{Coefficient $I(1;\alpha)$ of $\mathcal{P}_\zeta(aH/k)^3$ in the one-loop decoherence parameter of $(\hat X_\alpha,\hat Y_\alpha)$, Eq.~\eqref{eq:I-c}, with the sharp cutoff $k<q<aH$, and the number of e-folds after horizon crossing at which $\Delta_k = 1$, for $\mathcal{P}_\zeta = 2.1\times10^{-9}$.
The second column gives an observable that agrees with $\hat X_\alpha$ to second order.
The fourth row minimizes $I(1;\alpha)$.}
\label{tab:family}
\end{table}

\subsection{Physical picture}
\label{sec:picture}

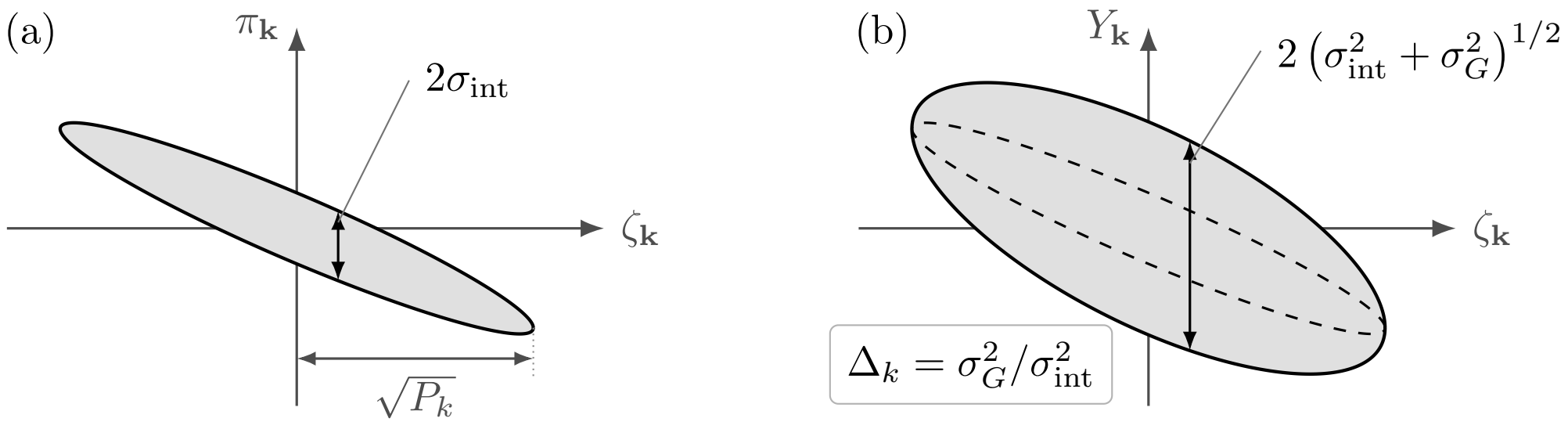
\begin{figure}[tbp]
\centering
\begin{tikzpicture}[
    >=Latex,
    axis/.style={->, semithick, black!70},
    width/.style={{Latex[length=1.6mm]}-{Latex[length=1.6mm]}, semithick},
    leader/.style={thin, black!55},
    every node/.style={font=\small}
]
% 1 sigma covariance ellipses: zeta = 2 cos t, momentum = -0.42 zeta + s sin t, with conditional width s.
% The negative slope is that of the growing mode, zetadot = -(k^2/a^2 H) zeta outside the horizon.
% Vertical chords at zeta = 0.35 run from edge to edge: length 2 s (1 - 0.35^2/4)^{1/2} = 1.97 s.
% (a) Pure state, s = 0.3.
\begin{scope}
    \node at (-2.25, 1.65) {(a)};
    \draw[axis] (-2.45, 0) -- (2.6, 0) node[right] {$\zeta_{\mathbf{k}}$};
    \draw[axis] (0, -1.5) -- (0, 1.7) node[left] {$\pi_{\mathbf{k}}$};
    \draw[draw=black, fill=black!12, thick, smooth, samples=150, domain=0:360]
        plot ({2.0*cos(\x)}, {-0.84*cos(\x) + 0.30*sin(\x)});
    \draw[width, black] (0.35, -0.442) -- (0.35, 0.148);
    \draw[leader] (0.35, 0.05) -- (0.95, 1.25) node[right, text=black] {$2\sigma_{\rm int}$};
    \draw[densely dotted, black!45] (2.0, -0.84) -- (2.0, -1.25);
    \draw[width, black!70] (0, -1.1) -- (2.0, -1.1) node[midway, below] {$\sqrt{P_k}$};
\end{scope}
% (b) Widened by the noise term, s = 0.9, so that Delta_k = (0.9^2 - 0.3^2)/0.3^2 = 8.
\begin{scope}[shift={(7.2,0)}]
    \node at (-2.25, 1.65) {(b)};
    \draw[axis] (-2.45, 0) -- (2.6, 0) node[right] {$\zeta_{\mathbf{k}}$};
    \draw[axis] (0, -1.5) -- (0, 1.7) node[left] {$Y_{\mathbf{k}}$};
    \draw[draw=black, fill=black!12, thick, smooth, samples=150, domain=0:360]
        plot ({2.0*cos(\x)}, {-0.84*cos(\x) + 0.9*sin(\x)});
    \draw[draw=black, dashed, semithick, smooth, samples=150, domain=0:360]
        plot ({2.0*cos(\x)}, {-0.84*cos(\x) + 0.30*sin(\x)});
    \draw[width, black] (0.35, -1.033) -- (0.35, 0.739);
    \draw[leader] (0.35, 0.55) -- (0.95, 1.5) node[right, text=black] {$2\left(\sigma_{\rm int}^2 + \sigma_G^2\right)^{1/2}$};
    \node[draw=black!30, rounded corners=2pt, fill=white, inner sep=4pt] at (-1.5, -1.15)
        {$\Delta_k = \sigma_G^2/\sigma_{\rm int}^2$};
\end{scope}
\end{tikzpicture}
\caption{Schematic phase-space picture of decoherence after horizon crossing.
Each curve shows the $1\sigma$ contour of the Gaussian Wigner function built from the covariance matrix $M$ in Eq.~\eqref{eq:Peff}, along which the Wigner function falls to $\mathrm{e}^{-1/2}$ of its maximum.
(a) The pure squeezed state of $(\hat\zeta_{\mathbf{k}},\hat\pi_{\mathbf{k}})$ has width $\sqrt{P_k}$ in $\zeta_{\mathbf{k}}$ and momentum width $\sigma_{\rm int} = (2\sqrt{P_k})^{-1}$ at fixed $\zeta_{\mathbf{k}}$, so that the vertical chord across the ellipse near $\zeta_{\mathbf{k}} = 0$ has length $2\sigma_{\rm int}$.
(b) A momentum $\hat Y_{\mathbf{k}} = \hat\pi_{\mathbf{k}} + \hat G_{\mathbf{k}}$ that contains a noise term built from environment modes, of variance $\sigma_G^2 \equiv \langle\hat G_{\mathbf{k}}\hat G_{-\mathbf{k}}\rangle'$, raises the width at fixed $\zeta_{\mathbf{k}}$ to $(\sigma_{\rm int}^2 + \sigma_G^2)^{1/2}$, which gives the decoherence parameter $\Delta_k = \sigma_G^2/\sigma_{\rm int}^2$ in Eq.~\eqref{eq:Delta-noise}.
The dashed ellipse repeats panel (a), and the figure is drawn for $\Delta_k = 8$.}
\label{fig:phase-space}
\end{figure}

For a Gaussian state, the covariance of the field and its momentum defines an ellipse in the phase plane, and for a pure state its area is the minimum allowed by the uncertainty relation.
After horizon crossing, the mean momentum at fixed field value follows the growing mode and is proportional to the field, with a slope growing in $a$.
Meanwhile, the width at fixed field value remains $(2\sqrt{P_k})^{-1}$, so the ellipse becomes thin and tilted~\cite{Polarski:1995jg}, as illustrated in Fig.~\ref{fig:phase-space}.
By Eq.~\eqref{eq:lemma}, any part of the chosen momentum that fluctuates randomly with respect to the field widens this ellipse, and the decoherence parameter is the ratio of its two-point correlation function to the squared width at fixed field value.

For $\hat\pi_o$, that random part is the long-wavelength component of the local spatial volume element, whose two-point correlation function grows as $a^6$ while the squared width at fixed field value stays constant.
This produces the $a^6$ growth found in Refs.~\cite{Sou:2022nsd,Sano:2025ird}, and Eq.~\eqref{eq:identity} shows that this random piece is a function of $\zeta$ alone.

For the time derivative, by contrast, the random part comes from the field redefinition $f$.
For superhorizon environment modes, where $\dot\zeta_{\mathbf{q}} \simeq -q^2\zeta_{\mathbf{q}}/(a^2H)$, combining the $\zeta\dot\zeta/H$ and spatial-gradient terms in Eq.~\eqref{eq:f} gives
\begin{equation}
\zeta_{\mathbf{k}} - \zeta_{n,\mathbf{k}} \simeq -\int_{\mathbf{q}}\frac{5-\mu^2}{4}\,\frac{q^2}{a^2H^2}\,\zeta_{\mathbf{q}}\zeta_{\mathbf{k}-\mathbf{q}},
\label{eq:f-superhorizon}
\end{equation}
so the long-wavelength curvature contains a coarse-grained average of the dimensionless gradient energy $(\partial\zeta)^2/(a^2H^2)$ of shorter modes.
For each fixed superhorizon environment mode, the time derivative of its contribution to Eq.~\eqref{eq:f-superhorizon} decays as $a^{-2}$, more slowly than the width of the system time derivative at fixed field value in the free theory, which decays as $a^{-3}$.
Integrated up to the expanding horizon cutoff, the total noise is dominated by modes near horizon crossing and is correlated over one Hubble volume.
Its variance decays only as $a^{-3}$, against $a^{-6}$ for the variance at fixed field value in the free theory, so the decoherence parameter scales as the power spectrum times the number of Hubble volumes in a comoving volume $k^{-3}$.
No further power of $\epsilon$ enters, because comoving and spatially flat gauges differ by a position-dependent time shift whose corresponding terms in $f$ carry no slow-roll factor.

%=====================================================================
\section{Ultra-slow roll}
\label{sec:usr}
%=====================================================================

Equation~\eqref{eq:identity} and approach (n) assume small $\epsilon$ without requiring small $\eta$.
They therefore follow the decoherence of our system operators through a transient phase where $\eta$ is of order one.
Even in linear perturbation theory, a transient phase of ultra-slow roll (USR) makes the onset of classicality, defined by sufficient phase-space squeezing, depend on the time of horizon crossing~\cite{N:2026lqn}.
Earlier studies examined decoherence across a transient USR phase with a massive entropic field as the environment~\cite{Brahma:2024ycc,Cielo:2026njg}, finding that its efficiency depends on the background at horizon crossing~\cite{Cielo:2026njg}.
In single-field inflation, no extra field is needed: the short-wavelength modes of $\zeta$ themselves act as the environment through the cubic action.
We adopt the reference environment of Sec.~\ref{sec:result}.
A USR phase with $\eta \simeq -6$ modifies approach (n) in two places.
The term $\eta\zeta^2/4$ in the field redefinition~\eqref{eq:f} ceases to be slow-roll suppressed~\cite{Fumagalli:2023zzl} and adds the momentum-independent term $\eta/4$ to the kernel $\mathscr{F}$.
In addition, the cubic action of $\zeta_n$ keeps the vertex $a^3\epsilon\,\dot\eta\,\zeta_n^2\dot\zeta_n/2$~\cite{Maldacena:2002vr}, which contributes whenever $\eta$ changes.
It sources the cubic coefficient $\psi_3^{(n)}$ of the wavefunctional of $\zeta_n$,
\begin{equation}
\psi_3^{(n)\prime} = -(L_k+L_q+L_{p})\,\psi_3^{(n)} + \frac{\eta'}{2}\,(A_k+A_q+A_{p}),
\label{eq:psi3n}
\end{equation}
with $L_q \equiv g_q'/g_q$ the logarithmic derivative of the mode function.
At leading order in $\epsilon$, for any time dependence of $\eta$ and any triangle, Eq.~\eqref{eq:lemma} then gives
\begin{equation}
\psi_3^{\rm eff} = \psi_3^{(n)} + 2(A_q+A_{p}-A_k)\,\mathscr{F} - 2\mathrm{i}z^2\left(\mathscr{F}'-\frac{\eta'}{4}\right),
\label{eq:route-n-usr}
\end{equation}
of which Eq.~\eqref{eq:route-n} is the slow-roll limit.
The term $\eta'/4$ comes from the canonical momentum of $\zeta_n$, which is shifted by $z^2\eta'\zeta_n^2/4$ from the vertex.
It cancels the derivative of the momentum-independent term $\eta/4$ in $\mathscr{F}$, so that the time derivative of the field has no term proportional to $\eta'$.

The Ward-identity evaluation of approach (o) fails during USR.
The squeezed-limit Ward identity assumes a constant soft dilatation mode, which requires $A_k\to 0$ as $k\to 0$~\cite{Namjoo:2012aa,Artigas:2026vfi}.
Superhorizon modes grow during USR, so $A_k$ stays finite and $-2A_k\mathscr{F}$ in Eq.~\eqref{eq:lemma} becomes as large as $\psi_3$ itself.
The operator identity~\eqref{eq:identity} still holds since it follows from the constraints alone.
For the growing USR mode, $\dot\zeta\simeq 3H\zeta$, the $\eta/4$ term and the $\zeta\dot\zeta/H$ term in $\mathscr{F}$ sum to $\eta/4+3=3/2$.
As a check of approach (n), this reproduces the known squeezed bispectrum $f_{\rm NL} = 5/2$ of USR in the convention $\zeta = \zeta_g + (3/5)f_{\rm NL}\zeta_g^2$~\cite{Namjoo:2012aa,Martin:2012pe}.

\begin{figure}[tbp]
\centering
\includegraphics[width=0.95\textwidth]{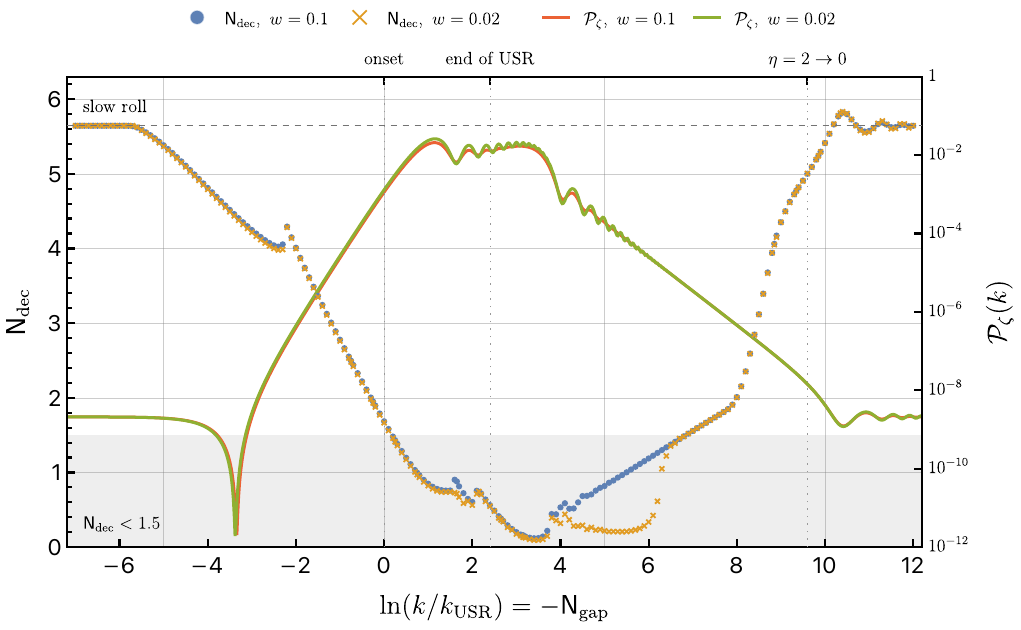}
\caption{Number of e-folds after horizon crossing at which $\Delta_k$ first reaches $1$ (symbols, left axis) and the power spectrum $\mathcal{P}_\zeta(k)$ (lines, right axis), versus $\ln(k/k_{\rm USR})$, where $k_{\rm USR}$ crosses the horizon at the onset of USR, so that $\ln(k/k_{\rm USR})\simeq-\mathsf{N}_{\rm gap}$, in the four-phase model described in Sec.~\ref{sec:usr}.
Dots are for the transition width $w = 0.1$, and crosses for $w = 0.02$.
Dotted vertical lines mark the three transitions.
The dashed horizontal line is the slow-roll value $5.64$.
The shaded band marks modes that first decohere less than $1.5$ e-folds after horizon crossing, where the environment band $k<q<aH$ spans less than a factor of five in momentum and the system mode is not yet well outside the horizon.
Sharp cutoff $k<q,p<aH$ and $\mathcal{P}_\zeta = 2.1\times10^{-9}$ in the first slow-roll phase.}
\label{fig:allscales}
\end{figure}

At leading order in $\epsilon$, the dynamics is fixed by $\eta(\bar{\mathsf{N}})$ alone.
We illustrate these effects with the background
\begin{equation}
\eta(\bar{\mathsf{N}}) = \sum_{j=1}^{3}\frac{\Delta\eta_j}{2}\left[1+\tanh\frac{\bar{\mathsf{N}}-\bar{\mathsf{N}}_j}{w}\right],
\label{eq:eta-profile}
\end{equation}
where $\bar{\mathsf{N}}$ is the number of e-folds counted from the onset of USR, $w$ is the width of each transition in e-folds, and
\begin{equation}
(\Delta\eta_1,\Delta\eta_2,\Delta\eta_3) = (-6,\,8,\,-2),
\qquad
(\bar{\mathsf{N}}_1,\bar{\mathsf{N}}_2,\bar{\mathsf{N}}_3) = (0,\,2.4,\,9.6).
\label{eq:eta-params}
\end{equation}
The parameter $\eta$ thus takes the values $0$, $-6$, $2$, $0$ in four successive phases and integrates to zero, so that $\epsilon$ returns to its initial value and the power spectrum forms a peak.
We denote by $\mathsf{N}_{\rm gap}$ the number of e-folds between horizon crossing of $k$ and the onset of USR, and normalize $\mathcal{P}_\zeta = 2.1\times10^{-9}$ in the first slow-roll phase, which gives a peak of $\mathcal{P}_\zeta \simeq 0.02$ for $w = 0.1$ and $0.03$ for $w = 0.02$.
We integrate the mode equations and Eq.~\eqref{eq:psi3n} numerically and evaluate Eq.~\eqref{eq:lemma} with the sharp cutoff $k<q,p<aH$.
To verify the numerical integration across sharp transitions, we also performed an independent calculation in the instantaneous-transition limit $w\to 0$ using piecewise-exact mode functions and analytic matching at each step.
The resulting decoherence time agrees with the results for $w = 0.02$ to within $0.01$ e-folds at $\mathsf{N}_{\rm gap} = 0, 1, \dots, 5$.
The resulting decoherence times across all scales, together with the linear power spectrum, are shown in Fig.~\ref{fig:allscales}.

Modes that cross the horizon six or more e-folds before the onset of USR decohere at the slow-roll value $\mathsf{N}_{\rm dec} = 5.64$ before USR begins, while modes crossing closer to the onset decohere sooner.
For example, a mode that crosses one e-fold before the onset decoheres $2.8$ e-folds after horizon crossing.
The small discontinuity near $-\mathsf{N}_{\rm gap}\simeq -2.25$ in Fig.~\ref{fig:allscales} arises because the decoherence parameter of a given mode is non-monotonic in time: a transient local maximum during USR exceeds unity on one side of this point but not on the other, which shifts the decoherence time to the subsequent growth.
Narrow transitions ($w\le 0.1$) give nearly identical results outside the shaded band in Fig.~\ref{fig:allscales}, and a broader transition delays the decoherence time by less than one e-fold.
The mode at the dip of the spectrum, whose own power is three orders of magnitude below that of slow roll, decoheres $4.4$ to $4.5$ e-folds after horizon crossing, about $1.2$ e-folds earlier than in slow roll.
This value uses the tree-level spectrum.
At the dip, the one-loop power induced by the peak can exceed the tree-level power.
In comparison, for modes that cross the horizon well before the onset of USR, dilatation invariance keeps such loop corrections small~\cite{Artigas:2026vfi}.
Modes crossing the horizon after the last transition differ from slow roll only through their own power, shifting the decoherence time by $(1/3)\ln[\mathcal{P}_{\zeta,\rm SR}/\mathcal{P}_\zeta(k)]$, and eventually return to the slow-roll value.
Meanwhile, modes crossing the horizon between about $0.2$ e-folds after the onset of USR and about four e-folds after its end, corresponding to the shaded band in Fig.~\ref{fig:allscales}, first decohere within $1.5$ e-folds of horizon crossing, where $k/(aH)\gtrsim 0.2$.
Modes crossing at the onset of USR itself first decohere within $1.7$ e-folds, so in both regimes the system mode is not yet well outside the horizon.

Across a transient USR phase, decoherence is governed primarily by the strength of short-wavelength fluctuations.
As $\epsilon$ drops exponentially during USR, the enhanced environment modes entering the field redefinition and cubic vertex accelerate decoherence even at the spectral dip, where the tree-level system power is three orders of magnitude below slow roll.
Large-scale modes crossing the horizon more than roughly six e-folds before USR keep their slow-roll decoherence time because they already decohere before USR begins.
Modes crossing near or shortly after the USR phase decohere before they are well outside the horizon, so the clean separation between a superhorizon system and a short-wavelength environment breaks down in this strong-enhancement regime.

%=====================================================================
\section{Discussion}
\label{sec:discussion}
%=====================================================================

The rapid decoherence of superhorizon curvature perturbations seen with the canonical momentum belongs to the subsystem defined with $\hat\pi_o$ rather than to the curvature perturbation itself.
To second order in scalar perturbations and first order in $\epsilon$, this momentum equals the functional derivative of the local Hamilton-Jacobi functional~\cite{Parry:1993mw,Ning:2023ybc}, together with $2a^3\epsilon\dot{\hat\zeta}$ and a quadratic term of order $\epsilon$.
This functional enters the wavefunction only as a phase.
Measurements of the field and its time derivative are blind to it.
Defining the subsystem by these two operators eliminates the boundary-term ambiguity and yields a closed-form decoherence parameter in the squeezed limit.
With the reference environment, Eq.~\eqref{eq:Delta-result} reaches unity at $5.6$ e-folds after horizon crossing.
Cutoffs between $0.01\,aH$ and $2\,aH$ and smooth time windows change the prefactor of Eq.~\eqref{eq:Delta-result} substantially.
However, the exponential growth of the decoherence parameter makes the decoherence time shift only logarithmically.
It stays between $5$ and $7.5$ e-folds for those cutoffs and between $5.2$ and $5.8$ e-folds at the two window minima when time is measured by the window-averaged scale factor.
Both the removal of the boundary-term contribution and the absence of slow-roll suppression hold across these short-distance choices.
The $(aH/k)^3$ growth itself requires an environment whose upper cutoff expands with the scale factor so that it keeps absorbing modes as they cross the horizon.
The IR contribution in Eq.~\eqref{eq:IR-local} requires no such expanding cutoff, yet it grows only as $(aH/k)^2$ and stays subdominant.
On its own it would reach unity only about nine e-folds after horizon crossing.
In a transient USR phase, modes crossing the horizon within a few e-folds before the onset decohere earlier, while modes crossing early enough to decohere beforehand keep their slow-roll decoherence time, as shown in Sec.~\ref{sec:usr}.

The action alone does not select these operators because each variational prescription fixes its own canonical momentum through boundary terms.
Equation~\eqref{eq:action} gives $\hat\pi_o$, adding $-B$ as a boundary term gives $\hat\pi_o - \delta B/\delta\zeta$, and demanding a finite late-time action as in holographic renormalization~\cite{Papadimitriou:2010as,Chandrasekaran:2021vyu} gives the renormalized momentum of Sec.~\ref{sec:layers}.
Even there, the decoherence parameter still depends on local boundary terms that vanish at late times.
Our momentum, $2a^3\epsilon\dot{\hat\zeta}$, lies outside all of these prescriptions.
It differs from each of them by $\epsilon\,Q$ in Eq.~\eqref{eq:identity} plus the variation of a functional of $\zeta$, and no boundary term can produce $\epsilon\,Q$ because $Q$ contains environment momenta.
Our system operators are instead fixed by the field operator and its time evolution.
Late-time observations record the field itself, while its time derivative is not measured independently of the field and only completes the specification of the subsystem.
In principle the time derivative is observable, yet outside the horizon its symmetrized correlator with the field decays as $\mathrm{e}^{-2\mathsf{N}}$ relative to $HP_k$.
The magnitude of their commutator is smaller than that of this correlator by a factor of $2\mathrm{e}^{-\mathsf{N}}$, a relative suppression far below the cosmic variance limit on cosmological scales~\cite{Maldacena:2015bha,Martin:2017zxs}.
For subsystems built from the field and a momentum commuting with the environment field operators, the squeezed bispectrum sets the lower bound~\eqref{eq:IR-bound}, which the minimally renormalized momentum exceeds by less than $7\%$ at $\lambda = 1$.

The frame of the short modes adds a further choice.
All rows of Table~\ref{tab:choices} except the last define short modes in global comoving coordinates.
When an observer defines the short modes and their momentum band relative to the long mode, the system momentum changes and the decoherence parameter vanishes at leading order in $k/q$ and in $\epsilon$, as shown in Sec.~\ref{sec:layers}.
The choice of system operators therefore depends on this frame~\cite{AliAhmad:2021adn,DeVuyst:2024khu} alongside the momentum and the field variable.

The inflationary action alone does not uniquely pick out the physical subsystem across momentum, observer frame, and field variable, leaving the choice between $\zeta$ and $\zeta_n$ unsettled.
We adopted $\zeta$ because it freezes outside the horizon in slow roll and connects directly to late-time observations~\cite{Maldacena:2002vr}, yet its unsuppressed decoherence comes from the field redefinition.
Since $\zeta$ is a nonlinear function of $\zeta_n$ whose interactions are slow-roll suppressed, the quadratic term $f$ in Eq.~\eqref{eq:f} mixes environment modes into the system mode.
In the linear-roll limit of Ref.~\cite{Cotler:2026flq}, where gravity decouples ($M_{\rm Pl}\to\infty$) at fixed $H$ and $V'$, the inflaton becomes a free field.
Using it as the clock that defines the reheating surface turns its fluctuations into fluctuations of the conformal factor $\zeta$ whose late-time superhorizon probability distribution is Gaussian (up to gradient corrections).
In this limit, the decoherence parameter of our system retains the value in Eq.~\eqref{eq:Delta-result} at fixed power spectrum, while the inflaton fluctuation stays in a pure Gaussian state.
Determining whether this decoherence governs the quantum-to-classical transition requires modeling reheating or post-inflationary measurement to identify the physical observables recorded in the late Universe.
Records of the primordial curvature perturbation in late-time matter components have recently been studied in Refs.~\cite{Kuroda:2026mtp,3215252}, taking $\zeta$ as the recorded variable.

In slow roll, the leading contribution in Eq.~\eqref{eq:Delta-result} comes from the squeezed limit.
Modes with $q\sim k$ give relative corrections of order $k/(aH)$ at fixed $\lambda$.
The momentum identity~\eqref{eq:identity} and the kernel in Eq.~\eqref{eq:route-n-usr} hold for arbitrary momentum triangles at the orders in $\epsilon$ retained here.
In slow roll, tensor environment modes do not change Eq.~\eqref{eq:Delta-result} at leading order in $\epsilon$.
For two short tensor modes, the kernel at order $\epsilon^0$ is removed by the same Hamiltonian constraint that cancels the boundary-term contribution, which leaves a contribution suppressed by $\epsilon^2$.
For one short scalar and one short tensor mode, the time shift between spatially flat and comoving gauges gives a contribution suppressed by a single power of $\epsilon$.
The interaction that dominates the decoherence in Ref.~\cite{Burgess:2026jyc} gives a kernel proportional to $(k/q)^2$ and grows only as $(aH/k)^2$ in our environment band.

\acknowledgments
YL is supported by the startup grant from SIMIS.
ZY is supported by the National Natural Science Foundation of China under Grant Nos. 12675059 and 12433001, and the National Key Research and Development Program of China under Grant No. 2023YFC2206704.
FZ is supported by the National Natural Science Foundation of China under Grant No. 12305075, Joint Fund for Scientific and Technological Research of Henan Province under Grant No. 235200810101, the High-Level Achievement Award and Cultivation Program of Henan Academy of Sciences under Grant No. 20262345003, and the Startup Research Fund of Henan Academy of Sciences under Grant No. 241841223.
The authors used Claude, Gemini, and GPT for assistance with writing, coding, plotting, checking, and reviewing.
The authors take full responsibility for the content of this paper.

%=====================================================================
\appendix
%=====================================================================

\section{Bulk and boundary parts of \texorpdfstring{$\psi_2$}{psi2}}
\label{app:gaussian-split}

The quadratic action for $\zeta$ splits into a bulk part and a total time derivative,
\begin{equation}
S^{(2)}[\zeta] = S_{\rm bulk}^{(2)}[\zeta] + \int^{\tau_0}\!\mathrm{d}\tau\,\frac{\mathrm{d}}{\mathrm{d}\tau}B^{(2)}[\zeta,\tau],
\end{equation}
where the standard bulk quadratic action is
\begin{equation}
\begin{aligned}
S_{\rm bulk}^{(2)}
&= \frac{1}{2}\int^{\tau_0}\!\mathrm{d}\tau\,\mathrm{d}^3x\,z^2\left[(\zeta')^2 - (\partial\zeta)^2\right]
\\
&= \frac{1}{2}\int^{\tau_0}\!\mathrm{d}\tau\int_{\mathbf{k}} z^2\left(\zeta'_{\mathbf{k}}\zeta'_{-\mathbf{k}} - k^2\zeta_{\mathbf{k}}\zeta_{-\mathbf{k}}\right).
\end{aligned}
\end{equation}
At the quadratic level, the wavefunctional is determined by the on-shell action, $\Psi_0[\zeta] \propto \exp(\mathrm{i}S_{\rm on\text{-}shell}^{(2)}[\zeta])$.
The classical solution that matches the boundary configuration at $\tau = \tau_0$ and selects the Bunch-Davies vacuum as $\tau \to -\infty(1-\mathrm{i}\varepsilon)$ takes the form
\begin{equation}
    \zeta_{\mathbf{k}}(\tau) = \zeta_{\mathbf{k}}(\tau_0)\,g_k(\tau)/g_k(\tau_0),
\end{equation}
where $g_k(\tau)$ solves the equation
\begin{equation}
    (z^2 g_k')' + z^2 k^2 g_k = 0.
\end{equation}
Integrating by parts in $\tau$ and using the equation of motion, with the contribution at early times vanishing under the $\mathrm{i}\varepsilon$ prescription, the on-shell bulk action reduces to
\begin{equation}
S_{\rm bulk, on\text{-}shell}^{(2)} = \frac{1}{2}\int_{\mathbf{k}} z^2\frac{g_k'}{g_k}\,\zeta_{\mathbf{k}}\zeta_{-\mathbf{k}}\Big|_{\tau_0}.
\end{equation}
Comparison with Eq.~\eqref{eq:wavefunction} then gives the bulk part $A_k$ of $\psi_2$ in Eq.~\eqref{eq:psi2-split}.

By contrast, the total time derivative integrates directly to its value on the final slice and multiplies the wavefunction by the phase $\mathrm{e}^{\mathrm{i}B^{(2)}}$.
At leading order in $\epsilon$, the quadratic part of Eq.~\eqref{eq:B} is
\begin{equation}
\begin{aligned}
B^{(2)}[\zeta]
&= \int\!\mathrm{d}^3x\left[-9a^3 H\,\zeta^2 + \frac{a}{H}(\partial\zeta)^2\right]
\\
&= \int_{\mathbf{k}}\left(-9a^3 H + \frac{ak^2}{H}\right)\,\zeta_{\mathbf{k}}\zeta_{-\mathbf{k}}.
\end{aligned}
\end{equation}
Combining the bulk and boundary contributions gives
\begin{equation}
\psi_2(k) = A_k + \psi_2^{\rm bdy}(k),
\qquad
\psi_2^{\rm bdy}(k) = 18\mathrm{i}a^3 H - \frac{2\mathrm{i}ak^2}{H}.
\end{equation}
Here the $k$-independent term originates from the volume term of Eq.~\eqref{eq:HJ}, while the $k^2$ term arises from the spatial curvature.
Since the boundary part is purely imaginary, the power spectrum $P_k = 1/(2\,\mathrm{Re}\,A_k)$ does not depend on the boundary term.

\section{Derivation of the effective cubic coefficient}
\label{app:lemma}

This appendix derives the one-loop decoherence parameter in Eq.~\eqref{eq:lemma}.
We work in the Schr\"odinger picture at the time of evaluation, in the field basis of Eq.~\eqref{eq:wavefunction}, so the time evolution is carried by $\Psi$.
The cubic couplings then enter in two independent ways: through the non-Gaussian part of $\Psi$, and through the definition of the system operators as nonlinear functions of the canonical variables.
The system operators in Eq.~\eqref{eq:XY-FG} differ from the canonical variables by quadratic operators built from environment modes, so their Gaussian effective purity is not directly the purity of a reduced state.
To relate the two, we construct a unitary transformation that maps the canonical variables onto the system operators up to a common environment-dependent factor that cancels in the effective purity.
The effective purity of the system operators in the state $\Psi$ then equals the canonical purity in the rotated state, and at one-loop order the rotation simply replaces $\psi_3$ by $\psi_3^{\rm eff}$.
The derivation proceeds in four steps: reducing the problem to a single Hermitian component, constructing the unitary rotation, evaluating the first-order rotated state, and eliminating the second-order state to obtain the one-loop decoherence parameter.

\paragraph{Single Hermitian component.}
Since the field is Hermitian, the system modes decompose into two independent Hermitian components,
\begin{equation}
\hat\zeta_{\mathbf{k}}^{R} = \frac{\hat\zeta_{\mathbf{k}} + \hat\zeta_{-\mathbf{k}}}{\sqrt{2}},
\qquad
\hat\zeta_{\mathbf{k}}^{I} = \frac{\hat\zeta_{\mathbf{k}} - \hat\zeta_{-\mathbf{k}}}{\sqrt{2}\,\mathrm{i}},
\end{equation}
and analogously for $\hat\pi_{\mathbf{k}}$, with canonical commutation relations $[\hat\zeta_{\mathbf{k}}^a,\hat\pi_{\mathbf{k}}^b]' = \mathrm{i}\delta_{ab}$ for $a,b\in\{R,I\}$.
Translation and parity invariance ensure that the mixed two-point functions and mixed commutator expectation values between the two components vanish, while assigning each component the same covariance matrix $M$ and commutator expectation value appearing in Eq.~\eqref{eq:Peff}.
The Gaussian effective state of the system modes therefore factorizes into two identical components, so it is enough to derive Eq.~\eqref{eq:lemma} for the $R$ component.
We denote this component simply by $\hat\zeta$ and $\hat\pi$, and work in unit comoving volume so that primed correlators coincide with ordinary expectation values and $[\hat\zeta,\hat\pi] = \mathrm{i}$.
In terms of these variables, the system operators take the form
\begin{equation}
\hat X = \hat\zeta + \kappa\hat F + \mathcal{O}(\kappa^2),
\qquad
\hat Y = \hat\pi + \kappa\hat G + \mathcal{O}(\kappa^2),
\end{equation}
where $\kappa$ counts powers of the cubic couplings, and the Hermitian quadratic operators $\hat F$ and $\hat G$ act only on environment modes and may contain environment momenta.
Likewise, we expand the state as $\Psi = \Psi_0 + \kappa\Psi_1 + \kappa^2\Psi_2 + \mathcal{O}(\kappa^3)$, where the Gaussian state $\Psi_0 = \chi_S\otimes\chi_E$ factorizes into a system state $\chi_S$ and an environment state $\chi_E$.
This factorization holds because the quadratic term of Eq.~\eqref{eq:wavefunction} is diagonal in momentum, so the Gaussian state is a product over Fourier modes.
Every step below is exact at $\mathcal{O}(\kappa^2)$.

The cubic terms of order $\kappa^2$ omitted from the system operators do not affect the effective purity at one loop.
Indeed, at this order they enter the covariance matrix and the commutator only through expectation values in the Gaussian state.
By Wick's theorem, each cubic term contributes only through the contraction of two of its three fields, which replaces it in both the covariance matrix and the commutator by a linear combination of the canonical variables with c-number coefficients.
Under any invertible real linear transformation $L$ of the two operators, the covariance matrix transforms as $M\to LML^{\rm T}$ and the commutator acquires the factor $\det L$, so $(\det L)^2$ cancels in Eq.~\eqref{eq:Peff} and the effective purity is invariant.
We may therefore drop these terms in what follows.

\paragraph{Unitary rotation.}
Since $\hat F$ and $\hat G$ need not commute, the system operators are not canonical,
\begin{equation}
[\hat X,\hat Y] = \mathrm{i}\left(1 - 2\kappa^2\hat D\right),
\qquad
\hat D \equiv \frac{\mathrm{i}}{2}[\hat F,\hat G],
\end{equation}
where $\hat D$ is Hermitian and acts on the environment alone.
Nevertheless, up to a unitary rotation, they coincide to second order in $\kappa$ with canonical variables multiplied by the common factor $1 - \kappa^2\hat D$.
To see this, we introduce the unitary operator $\hat U \equiv \mathrm{e}^{\mathrm{i}\kappa\hat K}$ with the Hermitian generator $\hat K \equiv \hat G\hat\zeta - \hat F\hat\pi$.
Since $\hat F$ and $\hat G$ commute with the system variables, the nested commutators read
\begin{equation}
\begin{aligned}
[\hat K,\hat\zeta] &= \mathrm{i}\hat F,
&\qquad
[\hat K,[\hat K,\hat\zeta]] &= \mathrm{i}[\hat G,\hat F]\hat\zeta = -2\hat D\hat\zeta,
\\
[\hat K,\hat\pi] &= \mathrm{i}\hat G,
&\qquad
[\hat K,[\hat K,\hat\pi]] &= -\mathrm{i}[\hat F,\hat G]\hat\pi = -2\hat D\hat\pi.
\end{aligned}
\end{equation}
Expanding the conjugated variables to second order in $\kappa$ gives
\begin{equation}
\begin{aligned}
\hat U^\dagger\hat\zeta\,\hat U
&= \hat\zeta - \mathrm{i}\kappa[\hat K,\hat\zeta] - \frac{\kappa^2}{2}[\hat K,[\hat K,\hat\zeta]] + \mathcal{O}(\kappa^3)
\\
&= \hat\zeta + \kappa\hat F + \kappa^2\hat D\hat\zeta + \mathcal{O}(\kappa^3),
\\
\hat U^\dagger\hat\pi\,\hat U
&= \hat\pi - \mathrm{i}\kappa[\hat K,\hat\pi] - \frac{\kappa^2}{2}[\hat K,[\hat K,\hat\pi]] + \mathcal{O}(\kappa^3)
\\
&= \hat\pi + \kappa\hat G + \kappa^2\hat D\hat\pi + \mathcal{O}(\kappa^3).
\end{aligned}
\end{equation}
Multiplying inside the conjugation by $1 - \kappa^2\hat D$ cancels the second-order terms and leaves
\begin{equation}
\hat X = \hat U^\dagger\left(1 - \kappa^2\hat D\right)\hat\zeta\,\hat U + \mathcal{O}(\kappa^3),
\qquad
\hat Y = \hat U^\dagger\left(1 - \kappa^2\hat D\right)\hat\pi\,\hat U + \mathcal{O}(\kappa^3).
\end{equation}
Moving $\hat U$ onto the state, we define the rotated state $\Phi \equiv \hat U\Psi$.
Since $\kappa^2\hat D$ is already of second order and commutes with the system variables, its contribution to every two-point correlator can be evaluated in the factorized Gaussian state, where $\hat D$ is replaced by $\langle\hat D\rangle \equiv \langle\chi_E|\hat D|\chi_E\rangle$.
For the $\hat X\hat X$ correlator, this gives
\begin{equation}
\begin{aligned}
\langle\Psi|\hat X^2|\Psi\rangle
&= \langle\Phi|\left(1 - 2\kappa^2\hat D\right)\hat\zeta^2|\Phi\rangle + \mathcal{O}(\kappa^3)
\\
&= \left(1 - 2\kappa^2\langle\hat D\rangle\right)\langle\Phi|\hat\zeta^2|\Phi\rangle + \mathcal{O}(\kappa^3),
\end{aligned}
\end{equation}
and the same factor multiplies the remaining entries of $M$ as well as the commutator,
\begin{equation}
\langle\Psi|[\hat X,\hat Y]|\Psi\rangle = \mathrm{i}\left(1 - 2\kappa^2\langle\hat D\rangle\right) + \mathcal{O}(\kappa^3).
\end{equation}
Consequently, the square of this factor cancels identically between the numerator and the denominator of Eq.~\eqref{eq:Peff}, so the effective purity of the system operators in $\Psi$ equals the Gaussian purity of the canonical variables in the rotated state $\Phi$, which is the square of the single-component purity $1/\sqrt{4\det M_\Phi}$.
Since the conjugated variables are canonical, and the system-environment cubic couplings contributing to the one-loop purity each couple to a single system mode in the infinite-volume limit, as shown below, this also equals the one-loop purity of the subsystem that they generate.

\paragraph{First-order rotated state.}
We next expand the rotated state in powers of $\kappa$,
\begin{equation}
\Phi = \Phi_0 + \kappa\Phi_1 + \kappa^2\Phi_2 + \mathcal{O}(\kappa^3),
\qquad
\Phi_0 = \Psi_0 = \chi_S\otimes\chi_E,
\qquad
\Phi_1 = \Psi_1 + \mathrm{i}\hat K\Psi_0.
\end{equation}
Expanding the cubic exponent of Eq.~\eqref{eq:wavefunction} to first order and isolating the terms linear in the system modes, where three identical choices of the momentum give the factor $-1/2$, we obtain
\begin{equation}
\hat\zeta_{-\mathbf{k}}\hat{\mathcal{M}}_{\mathbf{k}} + \hat\zeta_{\mathbf{k}}\hat{\mathcal{M}}_{-\mathbf{k}}
= \hat\zeta_{\mathbf{k}}^{R}\hat{\mathcal{M}}_{\mathbf{k}}^{R} + \hat\zeta_{\mathbf{k}}^{I}\hat{\mathcal{M}}_{\mathbf{k}}^{I},
\end{equation}
where the two components of $\hat{\mathcal{M}}$ are defined as for the field, and the momentum-space operators read
\begin{equation}
\begin{aligned}
\hat{\mathcal{M}}_{\mathbf{k}} &\equiv -\frac12\int_{\mathbf{q}}\psi_3(-\mathbf{k},\mathbf{q},\mathbf{p})\,\hat\zeta_{\mathbf{q}}\hat\zeta_{\mathbf{p}},
\\
\hat F_{\mathbf{k}}\Psi_0 &= \int_{\mathbf{q}}\mathscr{F}(\mathbf{q},\mathbf{p})\,\hat\zeta_{\mathbf{q}}\hat\zeta_{\mathbf{p}}\Psi_0,
\\
\hat G_{\mathbf{k}}\Psi_0 &= \int_{\mathbf{q}}\mathscr{G}(\mathbf{q},\mathbf{p})\,\hat\zeta_{\mathbf{q}}\hat\zeta_{\mathbf{p}}\Psi_0,
\end{aligned}
\end{equation}
with $\mathbf{p} \equiv \mathbf{k} - \mathbf{q}$.
The isolated system-mode points $\mathbf{q} = \pm\mathbf{k}$ and $\mathbf{p} = \pm\mathbf{k}$ have measure zero in the momentum integral, so $\hat F$ and $\hat G$ act exclusively on the environment.
For the chosen component, the corresponding environment operators are
\begin{equation}
\hat{\mathcal{M}} \equiv \hat{\mathcal{M}}_{\mathbf{k}}^R,
\qquad
\hat F \equiv \frac{\hat F_{\mathbf{k}} + \hat F_{-\mathbf{k}}}{\sqrt{2}},
\qquad
\hat G \equiv \frac{\hat G_{\mathbf{k}} + \hat G_{-\mathbf{k}}}{\sqrt{2}},
\end{equation}
so that the system-environment coupling in the first-order state takes the form $\Psi_1 = \hat\zeta\,\hat{\mathcal{M}}\,\Psi_0$.

In the field basis, the momentum is represented by $\hat\pi_{\mathbf{q}} = -\mathrm{i}\,\delta/\delta\zeta_{-\mathbf{q}}$.
Acting on the bulk Gaussian wavefunctional in Eq.~\eqref{eq:wavefunction}, obtained after removing the quadratic boundary phase from the full Gaussian wavefunctional of Appendix~\ref{app:gaussian-split}, gives
\begin{equation}
\hat\pi\,\Psi_0 = \mathrm{i}A_k\,\hat\zeta\,\Psi_0,
\qquad
\hat\pi_{\mathbf{q}}\chi_E = \mathrm{i}A_q\hat\zeta_{\mathbf{q}}\chi_E,
\end{equation}
which reduces any environment momenta inside $\hat F$ and $\hat G$ to the kernels $\mathscr{F}$ and $\mathscr{G}$.
Moreover, since the total environment momentum equals $\pm\mathbf{k}$ and does not vanish, moving environment momenta to the right to act on the environment state produces no commutator term.
Combining the two terms of $\Phi_1$ therefore gives
\begin{equation}
\begin{aligned}
\Phi_1
&= \Psi_1 + \mathrm{i}\left(\hat G\hat\zeta - \hat F\hat\pi\right)\Psi_0
\\
&= \hat\zeta\,\hat{\mathcal{M}}^{\rm eff}\,\Psi_0,
\qquad
\hat{\mathcal{M}}^{\rm eff} \equiv \hat{\mathcal{M}} + \mathrm{i}\hat G + A_k\hat F,
\end{aligned}
\end{equation}
where the Fourier-mode combination acting on $\Psi_0$ reads
\begin{equation}
\begin{aligned}
\hat{\mathcal{M}}_{\mathbf{k}}^{\rm eff}\,\Psi_0
&= \left(\hat{\mathcal{M}}_{\mathbf{k}} + \mathrm{i}\hat G_{\mathbf{k}} + A_k\hat F_{\mathbf{k}}\right)\Psi_0
\\
&= -\frac12\int_{\mathbf{q}}\psi_3^{\rm eff}(-\mathbf{k},\mathbf{q},\mathbf{p})\,\hat\zeta_{\mathbf{q}}\hat\zeta_{\mathbf{p}}\,\Psi_0,
\end{aligned}
\end{equation}
with
\begin{equation}
\psi_3^{\rm eff}(-\mathbf{k},\mathbf{q},\mathbf{p}) = \psi_3(-\mathbf{k},\mathbf{q},\mathbf{p}) - 2A_k\mathscr{F}(\mathbf{q},\mathbf{p}) - 2\mathrm{i}\mathscr{G}(\mathbf{q},\mathbf{p}),
\end{equation}
and analogously for $\mathbf{k}\to-\mathbf{k}$.

\paragraph{Second-order state.}
Decomposing $|\Phi_2\rangle$ with respect to the factorized Gaussian state gives three mutually orthogonal pieces,
\begin{equation}
\begin{aligned}
|\Phi_2\rangle &= c\,|\chi_S\rangle\otimes|\chi_E\rangle + |\chi_S^\perp\rangle\otimes|\chi_E\rangle + |\Phi_2^{\perp E}\rangle,
\\
c &\equiv \langle\Phi_0|\Phi_2\rangle,
\\
|\chi_S^\perp\rangle &\equiv \left(1 - |\chi_S\rangle\langle\chi_S|\right)\langle\chi_E|\Phi_2\rangle_E,
\end{aligned}
\end{equation}
where the second piece is orthogonal to the system state and the third to the environment state.
For any of the three system operators $\hat O_S$ entering the covariance matrix, its expectation value in $\Phi$ reads
\begin{equation}
\begin{aligned}
\langle\Phi|\hat O_S|\Phi\rangle
&= \langle\Phi_0|\hat O_S|\Phi_0\rangle
\\
&\quad + \kappa^2\Big[\langle\Phi_1|\hat O_S|\Phi_1\rangle + 2\,\mathrm{Re}\langle\Phi_0|\hat O_S|\Phi_2\rangle\Big] + \mathcal{O}(\kappa^3).
\end{aligned}
\end{equation}
Here the first-order cross term vanishes identically,
\begin{equation}
\langle\Phi_0|\hat O_S|\Phi_1\rangle = \langle\chi_S|\hat O_S\hat\zeta|\chi_S\rangle\langle\chi_E|\hat{\mathcal{M}}^{\rm eff}|\chi_E\rangle = 0,
\end{equation}
both because the system factor is an odd moment of a Gaussian state and because the environment factor is proportional to $\delta^3(\pm\mathbf{k})$, which vanishes for the system modes.

The three pieces of $|\Phi_2\rangle$ contribute to the last term as follows.
First, the environment-orthogonal piece drops out identically because the system operator acts trivially on the environment.
Second, the system-orthogonal piece adds a perturbation $\delta M_\perp$ of second order to the covariance matrix, whose first-order shift of $\det M$ is $(\det M_0)\,\mathrm{tr}(M_0^{-1}\delta M_\perp)$.
A real symplectic transformation to new canonical variables $(\hat q_S,\hat p_S)$ preserves $\det M$ and brings the pure Gaussian covariance matrix to $M_0 = \frac12 I_2$, where the system state is the vacuum of $\hat a \equiv (\hat q_S + \mathrm{i}\hat p_S)/\sqrt{2}$.
In these variables $M_0^{-1} = 2I_2$, so that
\begin{equation}
\begin{aligned}
(\det M_0)\,\mathrm{tr}\!\left(M_0^{-1}\delta M_\perp\right)
&= \frac12\,\mathrm{tr}\,\delta M_\perp
= \kappa^2\,\mathrm{Re}\langle\chi_S|\left(\hat q_S^2 + \hat p_S^2\right)|\chi_S^\perp\rangle
\\
&= 2\kappa^2\,\mathrm{Re}\langle\chi_S|\left(\hat a^\dagger\hat a + \frac{1}{2}\right)|\chi_S^\perp\rangle
\\
&= \kappa^2\,\mathrm{Re}\langle\chi_S|\chi_S^\perp\rangle = 0,
\end{aligned}
\end{equation}
confirming that this piece shifts $\det M$ only at fourth order in $\kappa$.
Third, the parallel piece contributes $2\,\mathrm{Re}\,c\,\langle\Phi_0|\hat O_S|\Phi_0\rangle$, which depends only on the real part of $c$.
Normalization of the state, together with the orthogonality of $\Phi_0$ and $\Phi_1$, fixes this real part,
\begin{equation}
2\,\mathrm{Re}\langle\Phi_0|\Phi_2\rangle = -\langle\Phi_1|\Phi_1\rangle.
\end{equation}
Any cubic terms in $\Psi_1$ involving only environment modes, as well as the decoupled $I$ component, therefore cancel identically between $\langle\Phi_1|\hat O_S|\Phi_1\rangle$ and the normalization term.

\paragraph{One-loop decoherence parameter.}
To evaluate the remaining contribution of $\Phi_1$, we define $\beta \equiv \langle\chi_E|(\hat{\mathcal{M}}^{\rm eff})^\dagger\hat{\mathcal{M}}^{\rm eff}|\chi_E\rangle$, so that $\langle\Phi_1|\Phi_1\rangle = P_k\beta$ and
\begin{equation}
\begin{aligned}
\langle\Phi|\hat O_S|\Phi\rangle
&= \langle\chi_S|\hat O_S|\chi_S\rangle
+ \kappa^2\beta\Big[\langle\chi_S|\hat\zeta\,\hat O_S\,\hat\zeta|\chi_S\rangle - P_k\langle\chi_S|\hat O_S|\chi_S\rangle\Big]
\\
&\quad + \delta O_{S,\perp} + \mathcal{O}(\kappa^3).
\end{aligned}
\end{equation}
Using $\langle\chi_S|\hat\zeta^2|\chi_S\rangle = P_k$, $\hat\pi|\chi_S\rangle = \mathrm{i}A_k\hat\zeta|\chi_S\rangle$, and $2\,\mathrm{Re}\,A_k\,P_k = 1$, the unperturbed covariance matrix reads
\begin{equation}
M_0 = P_k\begin{pmatrix}
1 & -\mathrm{Im}\,A_k \\
-\mathrm{Im}\,A_k & |A_k|^2
\end{pmatrix},
\qquad
4\det M_0 = 4(\mathrm{Re}\,A_k)^2 P_k^2 = 1.
\end{equation}
Evaluating the sandwiched expectation values for each of the three operators with Wick's theorem and the commutator gives
\begin{equation}
\begin{aligned}
\langle\chi_S|\hat\zeta^4|\chi_S\rangle
&= 3P_k^2 = 3P_k M_{0,11},
\\
\frac12\langle\chi_S|\hat\zeta\{\hat\zeta,\hat\pi\}\hat\zeta|\chi_S\rangle
&= \mathrm{Re}\langle\chi_S|\hat\zeta^3\hat\pi - \mathrm{i}\hat\zeta^2|\chi_S\rangle
\\
&= -3\,\mathrm{Im}\,A_k\,P_k^2 = 3P_k M_{0,12},
\\
\langle\chi_S|\hat\zeta\hat\pi^2\hat\zeta|\chi_S\rangle
&= \langle\chi_S|\left(-\mathrm{i}A_k^*\hat\zeta^2 + \mathrm{i}\right)\!\left(\mathrm{i}A_k\hat\zeta^2 - \mathrm{i}\right)|\chi_S\rangle
\\
&= 3|A_k|^2 P_k^2 - 2\,\mathrm{Re}\,A_k\,P_k + 1 = 3P_k M_{0,22}.
\end{aligned}
\end{equation}
The covariance matrix in $\Phi$ therefore rescales uniformly up to $\delta M_\perp$,
\begin{equation}
M_\Phi = \left(1 + 2\kappa^2 P_k\beta\right)M_0 + \delta M_\perp + \mathcal{O}(\kappa^3),
\end{equation}
so that
\begin{equation}
\begin{aligned}
4\det M_\Phi
&= \left(1 + 2\kappa^2 P_k\beta\right)^2\left(4\det M_0\right) + \mathcal{O}(\kappa^3)
\\
&= 1 + 4\kappa^2 P_k\beta + \mathcal{O}(\kappa^3).
\end{aligned}
\end{equation}
Finally, evaluating $\beta$ by Wick's theorem, where the cross term between $\pm\mathbf{k}$ vanishes and both terms contribute equally by parity, gives
\begin{equation}
\begin{aligned}
\beta
&= \langle\chi_E|\big(\hat{\mathcal{M}}_{\mathbf{k}}^{\rm eff}\big)^\dagger\hat{\mathcal{M}}_{\mathbf{k}}^{\rm eff}|\chi_E\rangle
\\
&= \frac14\cdot 2\int_{\mathbf{q}} P_q P_{|\mathbf{k}-\mathbf{q}|}\,\big|\psi_3^{\rm eff}(-\mathbf{k},\mathbf{q},\mathbf{p})\big|^2
\\
&= \frac12\int_{\mathbf{q}} P_q P_{|\mathbf{k}-\mathbf{q}|}\,\big|\psi_3^{\rm eff}(-\mathbf{k},\mathbf{q},\mathbf{p})\big|^2,
\end{aligned}
\end{equation}
where the factor of $2$ counts the two equal Wick contractions allowed by the symmetry of the kernel under exchange of the environment momenta.
Setting $\kappa = 1$, we obtain $\mathscr{P}_{\rm eff} = 1/(4\det M_\Phi) \simeq 1/(1 + \Delta_k)$ with $\Delta_k = 4P_k\beta$, reproducing Eq.~\eqref{eq:lemma} at one-loop order.
In the inflationary setting of Sec.~\ref{sec:result} and Appendix~\ref{app:observer}, this derivation reduces the one-loop purity of any quadratic operator redefinition to evaluating the kernels $\mathscr{F}$ and $\mathscr{G}$, and the noise-to-width ratio of Eq.~\eqref{eq:Delta-noise} follows when the state is Gaussian and the field is not redefined.

\section{Constraints and kernels}
\label{app:constraints}

This appendix collects the constraint derivation of the momentum identity~\eqref{eq:identity}, the squeezed-limit kernels used in Sec.~\ref{sec:result}, and the evaluation of the bispectrum lower bound and local counterterms in Sec.~\ref{sec:layers}.

\paragraph{Momentum from the constraints.}
In comoving gauge, $\delta\phi = 0$ and $h_{ij} = a^2\mathrm{e}^{2\zeta}\delta_{ij}$.
In ADM variables, the canonical momentum $\pi_o = -2\sqrt{h}\,K$ takes the form
\begin{equation}
\pi_o = -\frac{6a^3\mathrm{e}^{3\zeta}(H+\dot\zeta)}{N} + \frac{2a\mathrm{e}^{\zeta}(\partial_iN_i + \partial_i\zeta\,N_i)}{N}.
\label{eq:pi-ADM}
\end{equation}
The Hamiltonian and momentum constraints read
\begin{equation}
\begin{aligned}
N^2(R - 2V) - \dot\phi^2 + 6(H+\dot\zeta)^2 - 4(H+\dot\zeta)D_iN^i - D_{(i}N_{j)}D^{(i}N^{j)} + (D_iN^i)^2 &= 0,
\\
D_j\left[N^{-1}\left(E^j{}_i - \delta^j{}_iE\right)\right] &= 0,
\end{aligned}
\end{equation}
where $E_{ij} \equiv (\dot h_{ij} - D_iN_j - D_jN_i)/2$ and $E$ is its trace.
On the background, $V = H^2(3-\epsilon)$ and $\dot\phi^2 = 2\epsilon H^2$.
At first order in perturbations, the constraints are solved by Eq.~\eqref{eq:N-Ni-first}~\cite{Maldacena:2002vr}.

The lapse and shift enter the momentum only through $K$, which the Hamiltonian constraint fixes directly.
Introducing $K_{ij} \equiv E_{ij}/N$ and its traceless shear $\sigma_{ij}$, the Hamiltonian constraint divided by the squared lapse becomes
\begin{equation}
\frac23K^2 = 2V + \frac{\dot\phi^2}{N^2} - R + \sigma_{ij}\sigma^{ij}.
\label{eq:K-constraint}
\end{equation}
At $\mathcal{O}(\epsilon^0)$ the right-hand side is independent of the lapse, since $2V + \dot\phi^2/N^2 = 6H^2 + \mathcal{O}(\epsilon)$.
At zeroth order in spatial gradients, Eq.~\eqref{eq:K-constraint} therefore gives $K = 3H$, or equivalently
\begin{equation}
\frac{H+\dot\zeta}{N} = H,
\qquad
\pi_o = -6Ha^3\mathrm{e}^{3\zeta},
\end{equation}
to all orders in $\zeta$.
The lapse thus cancels $\dot\zeta$ in the first term of Eq.~\eqref{eq:pi-ADM}, leaving only the spatial volume element, which is the origin of the exponential factor in $B$.
Gradient corrections enter through the curvature and the shear, both of which vanish on the background.
At first order in perturbations and $\mathcal{O}(\epsilon^0)$, the shift in Eq.~\eqref{eq:N-Ni-first} gives
\begin{equation}
\sigma^i{}_j = \frac{1}{a^2H}\left(\partial_i\partial_j\zeta - \frac13\delta_{ij}\partial^2\zeta\right).
\end{equation}
Solving Eq.~\eqref{eq:K-constraint} for $K$ and expanding the momentum to second order in perturbations gives
\begin{equation}
\pi_o = \sqrt{h}\left[-6H + \frac{R}{2H} + \frac{R^2}{48H^3} - \frac{\sigma_{ij}\sigma^{ij}}{2H}\right] + \mathcal{O}(\epsilon,\zeta^3).
\label{eq:pi-from-K}
\end{equation}
Since the curvature and the shear start at first order in $\zeta$, the expansion terminates at four spatial derivatives.
With tensor modes, $h_{ij} = a^2\mathrm{e}^{2\zeta}(\mathrm{e}^{\gamma})_{ij}$, the curvature and the shear $\sigma^i{}_j\supset\dot\gamma_{ij}/2$ add $-(a/8H)(\partial_l\gamma_{ij})^2 - (a^3/8H)\dot\gamma_{ij}\dot\gamma_{ij}$ to the momentum at zeroth order in $\epsilon$, up to spatial total derivatives.
Here and in Eq.~\eqref{eq:identity} we keep only scalar perturbations.

The right-hand side of Eq.~\eqref{eq:pi-from-K} depends on $\zeta$ alone, so we can construct term by term the functional $B[\zeta]$ whose functional derivative it is, unique up to an additive constant.
First, since $\delta\sqrt{h}/\delta\zeta = 3\sqrt{h}$, the volume term is the derivative of $-2H\int\mathrm{d}^3x\sqrt{h}$.
Second, varying $\zeta$ rescales the spatial metric conformally, and in three dimensions the functional derivative of $\int\mathrm{d}^3x\sqrt{h}\,R$ with respect to $\zeta$ is $\sqrt{h}\,R$.
The curvature term in Eq.~\eqref{eq:pi-from-K} is therefore the derivative of
\begin{equation}
\begin{aligned}
\int\mathrm{d}^3x\,\frac{\sqrt{h}\,R}{2H}
&= -\frac{a}{2H}\int\mathrm{d}^3x\,\mathrm{e}^{\zeta}\left[4\partial^2\zeta + 2(\partial\zeta)^2\right]
\\
&= \frac{a}{H}\int\mathrm{d}^3x\,\mathrm{e}^{\zeta}(\partial\zeta)^2,
\end{aligned}
\end{equation}
where the second equality follows from an integration by parts.
Third, the last two terms of Eq.~\eqref{eq:pi-from-K} combine into
\begin{equation}
\sqrt{h}\left[\frac{R^2}{48H^3} - \frac{\sigma_{ij}\sigma^{ij}}{2H}\right] = -\frac{(\partial_i\partial_j\zeta)^2 - (\partial^2\zeta)^2}{2aH^3}.
\end{equation}
Since this expression is quadratic in $\zeta$, the corresponding piece of $B$ is cubic and equals one third of the integral of $\zeta$ multiplied by it.
Integrating by parts then gives
\begin{equation}
-\frac{1}{6aH^3}\int\mathrm{d}^3x\,\zeta\left[(\partial_i\partial_j\zeta)^2 - (\partial^2\zeta)^2\right]
= -\int\mathrm{d}^3x\,\frac{(\partial\zeta)^2\partial^2\zeta}{4aH^3}.
\end{equation}
Summing these three contributions reproduces Eq.~\eqref{eq:B} and establishes Eq.~\eqref{eq:identity} at zeroth order in $\epsilon$.
At first order in $\epsilon$, the lapse enters Eq.~\eqref{eq:K-constraint} through the kinetic term of the inflaton.
Substituting the first-order lapse adds $-\epsilon\dot\zeta$ to $K$, which produces the linear term $2a^3\epsilon\dot\zeta$ in Eq.~\eqref{eq:identity}.

We verified Eq.~\eqref{eq:pi-from-K} and the construction of $B$ symbolically in real space, and obtained the full identity~\eqref{eq:identity}, including its $\mathcal{O}(\epsilon)$ quadratic terms, by two independent methods.
In the first method, we solve the constraints directly at second order: the momentum constraint fixes the second-order lapse, and the Hamiltonian constraint then determines the second-order shift algebraically in Fourier space, while the transverse part of the shift drops out of the momentum at this order.
In this solution, the lapse and shift contributions to the momentum each depend on $\dot\zeta$, yet their sum at zeroth order in $\epsilon$ is independent of it, as required by Eq.~\eqref{eq:pi-from-K}.
In the second method, we evaluate the reduced Lagrangian using only the first-order lapse and shift, which is exact to cubic order because the second-order lapse and shift multiply the first-order constraints.
Differentiating with respect to $\dot\zeta$, without integrating by parts in time, reproduces Eq.~\eqref{eq:identity} with
\begin{equation}
\begin{aligned}
Q =\;& 6a^3\zeta\dot\zeta - \frac{3a^3}{H}\dot\zeta^2 + \frac{a}{H}\,\partial^{-2}\partial_i\partial_j(\partial_i\zeta\,\partial_j\zeta) \\
&+ \frac{a}{H^2}\left[(\partial_i\partial_j\zeta)(\partial_i\partial_j\partial^{-2}\dot\zeta) - (\partial^2\zeta)\,\dot\zeta\right] \\
&+ \frac{a}{H^2}\,\partial^{-2}\left[(\partial_i\partial_j\zeta)(\partial_i\partial_j\dot\zeta) - (\partial^2\zeta)(\partial^2\dot\zeta)\right].
\end{aligned}
\label{eq:Q-realspace}
\end{equation}
The inverse Laplacians arising from solving the constraints make $Q$ nonlocal, while its dependence on the time derivative prevents it from being written as the variation of a boundary functional of the field alone.

\paragraph{Squeezed-limit kernels.}
We now list the squeezed-limit kernels used in Sec.~\ref{sec:result}.
Acting on the Gaussian state with de Sitter mode functions, the environment operators satisfy
\begin{equation}
\dot{\hat\zeta}_{\mathbf{q}}\Psi_0 = l_q\,\hat\zeta_{\mathbf{q}}\Psi_0,
\qquad
l_q = -\frac{Hx^2}{1+\mathrm{i}x},
\end{equation}
so that the squeezed-limit kernel of $Q$ in Eq.~\eqref{eq:Q-realspace} takes the form
\begin{equation}
\mathscr{Q} = -\frac{\mathrm{i}Ha^3x^2}{(1+\mathrm{i}x)^2}\left[(1-\mu^2)x^3 - 4\mathrm{i}x^2 + (6-2\mu^2)x - (6-\mu^2)\mathrm{i}\right],
\label{eq:Q-kernel}
\end{equation}
which approaches $-(a/H)q^2(6-\mu^2)$ for superhorizon environment modes.
For the field redefinition $f$ in Eq.~\eqref{eq:f}, the identity
\begin{equation}
\mathbf{q}\cdot\mathbf{p} - \frac{(\mathbf{k}\cdot\mathbf{q})(\mathbf{k}\cdot\mathbf{p})}{k^2} = -q^2(1-\mu^2),
\qquad
\mathbf{p} \equiv \mathbf{k} - \mathbf{q},
\end{equation}
leads to a kernel that is exact for any triangle,
\begin{equation}
\mathscr{F} = -\frac{\tau}{2}(L_q + L_{p}) - \frac{\tau^2}{4}q^2(1-\mu^2),
\label{eq:F-kernel}
\end{equation}
where $L_q \equiv g_q'/g_q$ is the conformal-time logarithmic derivative of the mode function.
In ultra-slow roll, this kernel acquires the momentum-independent term $\eta/4$, as used in Sec.~\ref{sec:usr}.

In approach (o), acting with the dilatation operator $(3 - q\partial_q)$ on the boundary part of $\psi_2$ from Appendix~\ref{app:gaussian-split} gives
\begin{equation}
(3 - q\partial_q)\,\psi_2^{\rm bdy}(q) = 54\mathrm{i}a^3H - \frac{2\mathrm{i}aq^2}{H},
\end{equation}
while $2\mathrm{i}$ times the squeezed-limit kernel of $\delta B^{(3)}/\delta\zeta$ is exactly the opposite.
The two contributions cancel term by term, with the canceling volume terms originating from the factor $\mathrm{e}^{3\zeta}$.
Expanding $B$ directly to cubic order reproduces the same two terms of the cubic coefficient, the first from the volume term and the second from the gradient term, in agreement with the Ward identity.

\paragraph{Coefficients and the lower bound.}
The cubic polynomial entering Eq.~\eqref{eq:psi3-result} is
\begin{equation}
n(x,\mu) = -(1-\mu^2)x^3 + 4\mathrm{i}x^2 - (4-2\mu^2)x + (5-\mu^2)\,\mathrm{i}.
\label{eq:n-poly}
\end{equation}
For comparison, the bulk term in Ref.~\cite{Sano:2025ird} and the renormalized momentum in Sec.~\ref{sec:layers} give
\begin{equation}
n_{\rm bulk} = 2x - \mathrm{i},
\qquad
n_{\rm ren} = -\mathrm{i}x^2.
\end{equation}
Their difference, $-\mathrm{i}(1+\mathrm{i}x)^2$, is precisely the $\mathcal{O}(\epsilon)$ counterterm in $S_{\rm ct}$.
The four-gradient term of $B$, which is absent from $S_{\rm ct}$, does not contribute at leading order in $k/q$ because every field in it carries a spatial derivative.
The dimensionless coefficient in Eq.~\eqref{eq:Delta-result} is given by
\begin{equation}
I(\lambda) = \frac14\int_0^\lambda\!\mathrm{d}x\int_{-1}^1\!\mathrm{d}\mu\,|n|^2,
\label{eq:I-lambda}
\end{equation}
which evaluates to $I_{\rm bulk}(\lambda) = 2\lambda^3/3 + \lambda/2$ for the bulk term.

Since $\psi_3^{\rm eff} \propto n(1-\mathrm{i}x)^2/(1+x^2)^2$ by Eq.~\eqref{eq:psi3-result}, we separate its real and imaginary parts by rewriting
\begin{equation}
|n|^2 = \frac{\big|n(1-\mathrm{i}x)^2\big|^2}{(1+x^2)^2}.
\end{equation}
The real part $\mathrm{Re}[n(1-\mathrm{i}x)^2] = -2x^3$ is identical for the bulk term and the renormalized momentum, and produces the lower-bound coefficient in Eq.~\eqref{eq:IR-bound},
\begin{equation}
\begin{aligned}
I_{\rm Re}(\lambda)
&= 2\int_0^\lambda\frac{x^6}{(1+x^2)^2}\,\mathrm{d}x
\\
&= \frac{2\lambda^3}{3} - 4\lambda + 5\arctan\lambda - \frac{\lambda}{1+\lambda^2}.
\end{aligned}
\end{equation}
It scales as $2\lambda^7/7$ for $\lambda\ll 1$ and grows as $2\lambda^3/3$ for $\lambda\gg 1$.
For the bulk term, the imaginary part adds $5(4-\pi)/4$ at $\lambda = 1$.
For the renormalized momentum, $I_{\rm ren}(\lambda) \ge I_{\rm Re}(\lambda)$ follows directly from
\begin{equation}
I_{\rm ren}(\lambda) - I_{\rm Re}(\lambda) = \frac12\int_0^\lambda\frac{x^4(1-x^2)^2}{(1+x^2)^2}\,\mathrm{d}x \ge 0.
\end{equation}

\paragraph{Local counterterms.}
A real local functional of $\zeta$ added to the phase of $\Psi$ shifts $\psi_3$ by $\mathrm{i}$ times a real polynomial in the momenta, which in the squeezed limit reduces to a sum of terms proportional to $q^{2m}a^{3-2m}$.
The bulk quadratic coefficient and its real and imaginary parts read
\begin{equation}
A_q = \frac{2\mathrm{i}\epsilon a^3 H x^2}{1+\mathrm{i}x},
\qquad
\mathrm{Re}\,A_q = \frac{2\epsilon a^3 H x^3}{1+x^2},
\qquad
\mathrm{Im}\,A_q = \frac{2\epsilon a^3 H x^2}{1+x^2}.
\end{equation}
Since $A_q = -[A_{-q}]^*$, the real part is odd under $q\to -q$, while the imaginary part admits a local series in even powers of $q$.
Through the Ward identity, the renormalized momentum gives
\begin{equation}
\begin{aligned}
\psi_3^{\rm eff} &= \frac{2\epsilon a^3H}{(1+x^2)^2}\Big[2x^5 + \mathrm{i}x^4(1-x^2)\Big],
\\
\mathrm{Im}\,\psi_3^{\rm eff} &= 2\epsilon a^3H\sum_{m\ge2}(-1)^m(2m-3)\,x^{2m},
\end{aligned}
\end{equation}
where the series converges for $x < 1$ and has singularities at $x = \pm\mathrm{i}$.
Subtracting the local terms up to $m = M$ leaves a coefficient $I_M(\lambda)$ that converges to $I_{\rm Re}(\lambda)$ as $M\to\infty$ for every $\lambda < 1$.
At $\lambda = 1$, by contrast, the remainder grows as $I_M(1) \simeq M/2 - 1$ for large $M$.
The first such subtraction ($M = 2$) is the additional subtraction in Sec.~\ref{sec:layers} and gives $43/126 \simeq 0.34$ at $\lambda = 1$.
Finite local subtractions whose coefficients change with $M$ still approach $I_{\rm Re}(1)$.
For instance, expanding $\mathrm{Im}\,\psi_3^{\rm eff}/x^4$ in powers of $x^2-1/2$, which converges for $x<\sqrt2$ and does not depend on $\lambda$, and keeping the terms up to $m=14$ gives a coefficient that exceeds $I_{\rm Re}(1)$ by $5\times10^{-13}$.
Since this ratio is continuous in $x^2$ on $[0,\lambda^2]$ for any $\lambda$, the Weierstrass approximation theorem guarantees the existence of polynomials in $x^2$, representing local terms, whose subtraction brings the coefficient arbitrarily close to $I_{\rm Re}(\lambda)$.

\paragraph{Tensor environment modes.}
We expand the tensor perturbation as $\gamma_{ij} = \sum_s e^s_{ij}\gamma_s$, with polarization tensors normalized to $e^s_{ij}e^{s'}_{ij} = 2\delta_{ss'}$.
Each helicity then has the quadratic action
\begin{equation}
S_\gamma^{(2)} = \frac14\sum_s\int\mathrm{d}t\,\mathrm{d}^3x\,a^3\left[\dot\gamma_s^2 - a^{-2}(\partial\gamma_s)^2\right].
\end{equation}
Its mode function therefore matches that of $\zeta$ in de Sitter space, with canonical momentum $\pi_s = a^3\dot\gamma_s/2$ and Gaussian coefficient $A^{(\gamma)}_q = A_q/(4\epsilon) = \mathrm{i}aq^2/[2H(1+\mathrm{i}x)]$.
Since $P_q = 1/(2\,\mathrm{Re}\,A_q)$, the one-loop integral in Eq.~\eqref{eq:lemma} is invariant under a common rescaling of the Gaussian and cubic coefficients.
Any tensor kernel that has the same form in units of $A^{(\gamma)}_q$ as a scalar kernel has in units of $A_q$ therefore gives the same coefficient for each helicity.
In the squeezed limit, the soft mode dilates the short tensor modes, giving $\psi_3 = (3-q\partial_q)A^{(\gamma)}_q$ for two short modes of the same helicity.
For our system operators, the tensor terms of the momentum given below Eq.~\eqref{eq:pi-from-K} enter $\hat G$ with the opposite sign.
Using $\dot{\hat\gamma}_{s,\mathbf{q}}\Psi_0 = 2\mathrm{i}A^{(\gamma)}_q\hat\gamma_{s,\mathbf{q}}\Psi_0/a^3$, they give
\begin{equation}
\begin{aligned}
\mathscr{G}^{(\gamma)} &= \frac{aq^2}{4H} - \frac{\big(A^{(\gamma)}_q\big)^2}{a^3H},
\\
\psi_3^{\rm eff} &= (3-q\partial_q)A^{(\gamma)}_q - 2\mathrm{i}\mathscr{G}^{(\gamma)} = 0
\end{aligned}
\label{eq:tensor-cancel}
\end{equation}
for every $x$.
The Hamiltonian constraint at zeroth order in $\epsilon$ thus cancels the dilatation of the short tensor modes, just as it removes the boundary term for the scalar modes.
The leading non-vanishing contribution from two short tensor modes is of order $\epsilon A^{(\gamma)}_q$ and gives $\epsilon^2\mathcal{P}_\zeta(aH/k)^3$.
For the second row of Table~\ref{tab:choices}, $B$ contains no tensor modes, so $\psi_3^{\rm eff} = (3-q\partial_q)A^{(\gamma)}_q$, which has the same form as the scalar kernel and adds $7/6$ for each helicity.
For the third row, the curvature term of $S_{\rm ct}$ cancels the gradient term in $\psi_3 = 2\mathrm{i}\mathscr{G}^{(\gamma)}$, leaving $\psi_3^{\rm eff} = -2\mathrm{i}\big(A^{(\gamma)}_q\big)^2/(a^3H)$, which adds $1/10$ for each helicity at $\lambda = 1$.
For the fifth row, the lapse couples $\zeta_n$ to the quadratic Hamiltonian of each field with the same coefficient, so each helicity again adds $\epsilon^2\lambda/2$.

Environments with one short scalar and one short tensor mode are suppressed in the squeezed limit by transversality.
Since $e^s_{ij}(\mathbf{p})p_j = 0$, every local kernel is proportional to $e^s_{ij}(\mathbf{p})q_iq_j = e^s_{ij}(\mathbf{p})k_ik_j$, which is of relative order $(k/q)^2$.
The band integral is therefore dominated by $q\sim k$ and grows only as $(aH/k)^2$, with its scaling in $\epsilon$ set by the spectrum of the short scalar mode.
Accordingly, the $\zeta\zeta\gamma$ term of the Hamilton-Jacobi functional at zeroth order in $\epsilon$ gives $(\mathcal{P}_\zeta/\epsilon)(aH/k)^2$ in the first two rows, while the vertices of first order in $\epsilon$ give $\epsilon\,\mathcal{P}_\zeta(aH/k)^2$ in the third, fifth, and sixth rows.
The exception is the case of our system operators, where the time shift between spatially flat and comoving gauges induces a trace contribution from the tensor perturbation.
Its projection onto $\zeta$ carries $k_ik_j/k^2$, avoiding the $(k/q)^2$ suppression and contributing at order $\epsilon\,\mathcal{P}_\zeta(aH/k)^3$ through the system momentum.

\section{Short modes defined relative to the long mode}
\label{app:observer}

This appendix derives the last row of Table~\ref{tab:choices}.
We work in the variables of approach (n) at leading order in $k/q$ and in slow roll with constant $\epsilon$, for a long mode $\zeta_{n,L}$ that is frozen outside the horizon.

\paragraph{Dressed operators.}
An observer who uses the long-wavelength inflaton as a clock and proper distances as rulers evaluates the short modes when the long-wavelength inflaton takes a reference value and at fixed physical position.
To first order in the long mode, the short-wavelength field measured by this observer is the dressed field
\begin{equation}
\tilde\zeta_n(\mathbf{x},t) \equiv \zeta_n\!\left(\mathrm{e}^{-\zeta_{n,L}}\mathbf{x},\,t + \zeta_{n,L}/H\right),
\label{eq:dressed}
\end{equation}
which combines a time translation by $\zeta_{n,L}/H$ with a spatial dilatation, as in the local coordinates in Refs.~\cite{Pajer:2013ana,Dai:2015rda}.
The operator $\hat J$ generates this transformation on the short modes,
\begin{equation}
\mathrm{i}\left[\hat J,\hat\zeta_n(\mathbf{x})\right] = \left(\frac{1}{H}\partial_t - x^i\partial_i\right)\hat\zeta_n(\mathbf{x}),
\label{eq:J-def}
\end{equation}
corresponding to the Hamiltonian of the bulk quadratic action of the short modes and the generator of dilatations, which also fixes its action on their momenta.
As in Appendix~\ref{app:lemma}, $\hat\zeta_{n,L}$ and $\hat\pi_{n,L}$ denote a single Hermitian component of the long mode, which at leading order in $k/q$ is uniform over the region probed by the short modes.
The dressed short-mode operators, $\hat{\tilde\zeta}_n = \hat W\hat\zeta_n\hat W^\dagger$ and $\hat{\tilde\pi}_n = \hat W\hat\pi_n\hat W^\dagger$, follow from the undressed ones by conjugation with the unitary operator $\hat W \equiv \exp(\mathrm{i}\hat\zeta_{n,L}\hat J)$.
The system operators that commute with all dressed short-mode operators are therefore
\begin{equation}
\hat W\hat\zeta_{n,L}\hat W^\dagger = \hat\zeta_{n,L},
\qquad
\hat W\hat\pi_{n,L}\hat W^\dagger = \hat\pi_{n,L} - \hat J,
\label{eq:pi-observer}
\end{equation}
defining the subsystem $(\hat\zeta_n,\hat\pi_n - \hat J)$ in Table~\ref{tab:choices}.

\paragraph{Cancellation of the squeezed-limit coupling.}
In the notation of Eq.~\eqref{eq:lemma}, this choice corresponds to $\hat F = 0$ and $\hat G = -\hat J$.
On the Gaussian state, the short-mode Hamiltonian acts as $\mathrm{i}\partial_t$ and the dilatation rescales the argument of $A_q$, so that
\begin{equation}
\mathscr{G} = \frac{\mathrm{i}}{2}\left[\frac{1}{H}\partial_t - (3 - q\partial_q)\right]A_q,
\label{eq:G-observer}
\end{equation}
with the time derivative taken at fixed comoving wavenumber $q$.
Equation~\eqref{eq:lemma} then yields
\begin{equation}
\psi_3^{\rm eff} = \psi_3^{(n)} + \left[\frac{1}{H}\partial_t - (3 - q\partial_q)\right]A_q,
\label{eq:psi3-observer}
\end{equation}
where $\psi_3^{(n)}$ is the cubic wavefunction coefficient of $\zeta_n$.
For constant $H$, the bracket annihilates $a^3 H x^2/(1+\mathrm{i}x)$, since the transformation in Eq.~\eqref{eq:dressed} is then a de Sitter isometry that leaves the state invariant.
In slow roll, substituting $A_q = 2\mathrm{i}\epsilon a^3 H x^2/(1+\mathrm{i}x)$ together with $\dot H = -\epsilon H^2$ gives
\begin{equation}
\begin{aligned}
\left[\frac{1}{H}\partial_t - (3 - q\partial_q)\right]A_q
&= \frac{2\mathrm{i}\epsilon^2 a^3 H x^2}{(1+\mathrm{i}x)^2} + \mathcal{O}(\epsilon^3)
\\
&= \frac{2\mathrm{i}\epsilon^2 a q^2}{H(1+\mathrm{i}x)^2} + \mathcal{O}(\epsilon^3),
\end{aligned}
\end{equation}
which equals minus the squeezed limit of $\psi_3^{(n)}$ corresponding to the kernel $n_n = \mathrm{i}\epsilon$ in Sec.~\ref{sec:layers}.
Hence $\psi_3^{\rm eff} = 0$ at leading order in $k/q$ and in $\epsilon$ for all $x$, in both its real and imaginary parts, and the decoherence parameter of these operators vanishes at this order.
The same dressing applies to the short tensor modes, so $\hat J$ also contains their Hamiltonian and dilatation generator.
Their mode functions have the same form, so the bracket in Eq.~\eqref{eq:psi3-observer} cancels their squeezed-limit kernel in the same way.
For power-law inflation with exact mode functions, we verified numerically that the two terms in Eq.~\eqref{eq:psi3-observer} cancel up to a relative difference of order $\epsilon$.

\paragraph{Environment cutoff and Hilbert-space partition.}
This cancellation requires the environment band to be defined on the dressed modes, that is, as a band of physical wavenumbers at the reference value of the clock, with $H$ evaluated on that reference slice.
A cutoff at fixed physical momentum is also used in Ref.~\cite{Cotler:2026flq}, where the conformal-factor dependence it induces in the one-loop factors cancels against the inner-product measure, as verified explicitly in $2+1$ dimensions.
By contrast, a fixed comoving cutoff $\mathcal{C}(q/q_{\max})$ leaves a term $q\,(\mathrm{d}\mathcal{C}/\mathrm{d}q)\,A_q$ at the edge of the band, while a cutoff $\mathcal{C}(x)$ at fixed global $x = q/(aH)$ still leaves $\epsilon\,x\,(\mathrm{d}\mathcal{C}/\mathrm{d}x)\,A_q$ from the time dependence of $H$.

Reference~\cite{Nelson:2016kjm} raised the question of whether the squeezed-limit coupling that decoheres $\zeta$ persists in the coordinates of a local observer.
Reference~\cite{Sano:2025ird} argued that this coupling cannot be removed because redefining the environment variables merely changes the integration variables of the partial trace.
That argument holds for a fixed system, whose purity is independent of how the environment is parameterized.
Here, however, the dressing in Eq.~\eqref{eq:dressed} depends on the long mode and shifts the system momentum to $\hat\pi_n - \hat J$, thereby defining a different partition of the Hilbert space.

\bibliographystyle{JHEP}
\bibliography{refs}

\end{document}